\documentclass{article}

\usepackage[nonatbib,dblblindworkshop,final]{neurips_2026}
\workshoptitle{AI for Drug Discovery: Bridging the Translation Gap}
\usepackage[numbers,sort&compress]{natbib}

\makeatletter
\renewcommand{\@noticestring}{%
  40th Conference on Neural Information Processing Systems (NeurIPS 2026). Workshop: AI for Drug Discovery -- Bridging the Translation Gap. Code: \protect\url{https://github.com/mogam-ai/HydraFlow}.%
}
\makeatother

\usepackage[utf8]{inputenc}
\usepackage[T1]{fontenc}
\usepackage{hyperref}
\usepackage{url}
\usepackage{booktabs}
\usepackage{amsfonts}
\usepackage{bbm}
\usepackage{amsmath}
\usepackage{amssymb}
\usepackage{mathtools}
\usepackage{nicefrac}
\usepackage{microtype}
\usepackage{xcolor}
\newif\ifshowrevisions
\showrevisionsfalse
\newcommand{\new}[1]{\ifshowrevisions\textcolor{blue}{#1}\else#1\fi}
\newcommand{\revisioncolor}{\ifshowrevisions\color{blue}\else\color{black}\fi}
\usepackage{graphicx}
\usepackage{capt-of}
\usepackage{float}
\usepackage{wrapfig}
\usepackage{bibunits}

\graphicspath{{figs/}}

\newcommand{\E}{\mathbb{E}}
\newcommand{\gs}{\gamma}

\defaultbibliographystyle{plainnat}
\defaultbibliography{refs}

\title{HydraFlow: A Controlled Comparison of Guidance Mechanisms for
5\('\)UTR Design}

\author{%
  \hypersetup{hidelinks}%
  {Jae-Won Lee}\textsuperscript{1},
  {Sang-Heon Lee}\textsuperscript{1},
  {Seungjin Choi}\textsuperscript{2},
  {Hyunjin Shin}\textsuperscript{1} \\
  \normalfont\textsuperscript{1}\href{https://mogam.re.kr}{Mogam Institute for Biomedical Research, Korea} \\
  \normalfont\textsuperscript{2}\href{https://assist.ac.kr}{aSSIST University, Korea} \\
  \normalfont\small\texttt{\{jaewon.lee,sangheon.lee,hyunjin.shin\}@mogam.re.kr},
  \texttt{seungjin.choi.mlg@gmail.com} \\
}

\begin{document}
\maketitle

\begin{bibunit}

\begin{abstract}
Designing 5\('\)UTRs with desired translational properties requires searching a
sequence space far larger than any assay can cover. Guided discrete generative
models can steer samples toward a target property, but attaining the target
does not establish that the samples resemble the sequences that naturally
satisfy it. We present HydraFlow, a shared discrete-flow platform built on the
RNA-pretrained HydraRNA encoder, and use it to conduct a controlled comparison
of three classifier-free and three predictor-guided mechanisms for mRNA
5\('\)UTR design. We test these methods on a 2D benchmark with a closed-form
conditional and an MPRA library targeting mean ribosome load (MRL) and minimum
free energy (MFE). An exact-posterior diagnostic shows that logit-level
classifier-free guidance (Logit-CFG) and posterior-based discrete guidance
matching (DGM-post) share the same ideal posterior at $\gs=1$, yet DGM-post
learns a correction closer to the oracle. In MPRA, predictor-guided methods
achieve mean normalized Wasserstein-1 distances of $27\%$ to $30\%$ across MRL,
MFE, and GC content, versus approximately $43\%$ for classifier-free methods.
\new{These results highlight differences in distributional fidelity and
computational efficiency among guidance methods for 5\('\)UTR generation.}
\end{abstract}

\section{Introduction}

The 5\('\) untranslated region (5\('\)UTR) is a key design element in mRNA
therapeutics and vaccines \citep{pardi2018mrna,jin2025mrna}. By regulating
ribosome recruitment and translation initiation \citep{barrett2012regulation},
it influences translational output, which massively parallel reporter assays
(MPRAs) quantify at scale as mean ribosome load (MRL)
\citep{sample2019human}. Yet even a 50\,nt 5\('\)UTR has $4^{50}$ possible
sequences, whereas the largest libraries assay only on the order of $10^5$
sequences.

Guided generative models provide a way to search sequence spaces of this size
by steering samples toward a target property
\citep{tang2024novo,huang2024latent,xiong2026property,chen2025discrete}.
However, target attainment alone is not sufficient for evaluating a design
method. Target and side properties can be correlated: a method may increase
predicted translation while shifting GC content or folding stability away from
the distributions observed among sequences that meet the target. Such a method
can reach the target while generating samples that are unrepresentative of the
target subset.

To study this trade-off, we develop HydraFlow, a shared discrete-flow platform
built on the RNA-pretrained HydraRNA encoder~\citep{li2025hybrid}. We use it to compare three
classifier-free and three predictor-guided mechanisms for mRNA 5\('\)UTR design
\citep{ho2022classifier,nisonoff2025unlocking,wan2025discrete,schiff2025simple}.
We evaluate these mechanisms in two complementary settings: a 2D benchmark with
a closed-form target conditional and an MPRA library targeting mean ribosome
load (MRL) and minimum free energy (MFE). Within the toy benchmark, an
exact-posterior diagnostic examines why Logit-CFG and DGM-post diverge. Across
both settings, we assess target attainment, distributional fidelity, sample
validity, and computational cost.

\section{Problem setup and guidance methods}
\label{sec:framework}

\begin{figure}[t]
\centering
\includegraphics[width=\linewidth]{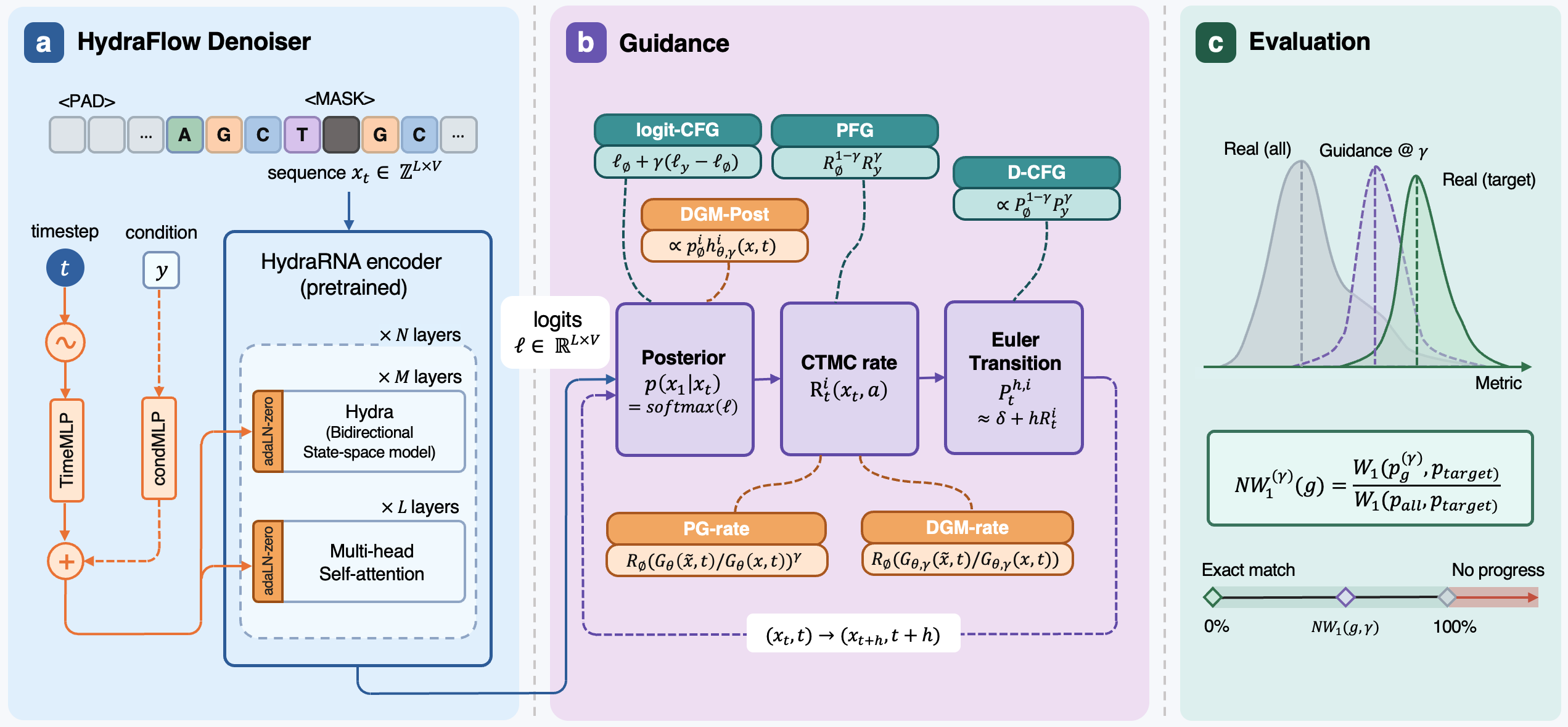}
\caption{HydraFlow, guidance intervention points, and distributional
evaluation. \textbf{a}, HydraFlow maps a partially masked sequence $x_t$, time
$t$, and an optional target condition $y$ to coordinate-wise clean-token
logits. Details are provided in Appendix~\ref{sec:appendix-hydraflow}.
\textbf{b}, Six method variants modify the posterior, continuous-time Markov chain
(CTMC) rate, or Euler
transition. Classifier-free variants combine conditional and
unconditional ($\varnothing$) outputs, whereas predictor-guided variants
reweight an unguided generator using auxiliary predictors.
\textbf{c}, Normalized $W_1$ compares
the generated distribution $p_g^{(\gs)}$ with the real target subset
$p_{\mathrm{target}}$, relative to the real-all baseline $p_{\mathrm{all}}$.
}
\label{fig:architecture}
\end{figure}

\subsection{Problem setup}
\label{sec:problem-setup}
Let $\mathcal V$ be a vocabulary of size $V$ and
$\mathcal X=\mathcal V^L$ the sequence space, where $L$ is the sequence
length, and write $x=(x^1,\ldots,x^L)\in\mathcal X$. Discrete flow matching transports a source distribution $p_0$ at $t=0$ to
the data distribution $p_1$ at $t=1$; let $p_t$ denote the marginal
distribution at an intermediate time $t$. Given a clean endpoint $x_1$, a
common discrete flow matching construction makes the conditional path tractable by factorizing it
across coordinates \citep{gat2024discrete,wan2025discrete}:
\begin{equation}\label{eq:main-factorization}
  p_{t\mid1}(x_t\mid x_1)=\prod_{i=1}^L
  p_{t\mid1}^i(x_t^i\mid x_1^i).
\end{equation}
\new{For each coordinate $i$ and token $a\in\mathcal V$, the denoiser
estimates the marginal posterior of the clean token,}
$p_{1\mid t}^i(a\mid x_t)=\new{\mathbb P}(x_1^i=a\mid x_t)$.
For target-conditioned generation, the corresponding posterior is
$p_{1\mid t}^i(a\mid x_t,y)$.

\subsection{Discrete flow matching}
\label{sec:dfm}

Following Gat et al.~\citep{gat2024discrete}, we use a masking path: let
$\mathbbm{m}\new{\in\mathcal V}$ denote the mask token and set
$p_0=\delta_{\mathbbm{m}}$. We define the conditional path
\begin{equation}\label{eq:main-path}
  p_{t\mid1}^i(x_t^i\mid x_1^i)=
  \kappa_t\delta_{x_1^i}(x_t^i)+(1-\kappa_t)p_0(x_t^i),
  \qquad \kappa_0=0,\ \kappa_1=1.
\end{equation}
The corresponding marginal CTMC rate is expressed through the clean-token
posterior~\citep{campbell2024generative}.
\new{For candidate token $a$ at coordinate $i$, the coordinate-wise transition rate is}
\begin{equation}\label{eq:main-rate}
  R_t^i(x,a)=
  \frac{\dot{\kappa}_t}{1-\kappa_t}
  \left[p_{1\mid t}^i(a\mid x)-\delta_{x^i}(a)\right]\new{.}
\end{equation}
\new{The rates satisfy $\sum_{a\in\mathcal V} R_t^i(x,a)=0$.} With step size
$h=1/K$, Euler sampling updates each coordinate according to
\begin{equation}
  x_{t+h}^i\sim P_t^{h,i}(\cdot\mid x_t),\qquad
  P_t^{h,i}(a\mid x)=\delta_{x^i}(a)+hR_t^i(x,a),
  \qquad i=1,\ldots,L,
\end{equation}
then repeats this update for $K$ steps.

\subsection{Guidance formulations}
\label{sec:methods}

Figure~\ref{fig:architecture}\textbf{b} groups the six variants into
classifier-free and predictor-guided families. Classifier-free guidance (CFG)
combines target-conditioned and null-conditioned outputs from a single denoiser
\citep{ho2022classifier}, whereas predictor-guided methods reweight an
unguided generator with an auxiliary predictor
\citep{nisonoff2025unlocking,wan2025discrete}.
\new{Table~\ref{tab:methods} (Appendix~\ref{sec:appendix-methods}) lists the
variants. CFG geometrically mixes the posterior $p$, off-diagonal rate $R$,
or Euler transition $P$:}
\begin{equation}\label{eq:main-cfg}
  X_t^{(\gs)}\propto
  [X_t\mid y]^{\gs}[X_t]^{1-\gs},
  \qquad X\in\{p,R,P\}.
\end{equation}
For $X=p$, $R$, and $P$, this gives Logit-CFG
\citep{ho2022classifier}, PFG \citep{nisonoff2025unlocking}, and D-CFG
\citep{schiff2025simple}, respectively.
Here $\gs=0$ gives unconditional generation, $\gs=1$ recovers conditional
generation, and $\gs>1$ extrapolates the conditional signal, as commonly used
to strengthen conditioning in image diffusion
\citep{ho2022classifier,saharia2022imagen}.

PG-rate \citep{nisonoff2025unlocking} reweights the unguided rate using \new{predictor}
$G_\theta(x,t)\approx p(y=1\mid x_t=x)$.
\new{For $\tilde{x}$ obtained by replacing coordinate $i$ of $x$ with $a$,}
the corrected rate is
\begin{equation}\label{eq:main-pg}
  R_t^{(\gs)}(x,\tilde{x})=
  R_t(x,\tilde{x})
  \left[
    \frac{G_\theta(\tilde{x},t)}{G_\theta(x,t)}
  \right]^{\gs},
  \qquad \tilde{x}\ne x.
\end{equation}

DGM~\citep{wan2025discrete} defines a target endpoint distribution by
density-ratio reweighting,
\begin{equation}\label{eq:main-target}
  q_1(x)=\frac{1}{Z}p_1(x)r(x),
  \qquad r(x)=\frac{q_1(x)}{p_1(x)}.
\end{equation}
A guidance head $h_\theta$ estimates the noisy-state conditional expectation
of $r(x_1)$. For a conditional target, $q_1(x)=p_1(x\mid y)$, and
\begin{equation}\label{eq:main-dgmpost}
  q_{1\mid t}^i(a\mid x)=p_{1\mid t}^i(a\mid x,y)=
  \frac{p(y\mid x_1^i=a,x_t=x)}{p(y\mid x_t=x)}
  p_{1\mid t}^i(a\mid x).
\end{equation}
DGM-post uses this posterior correction, whereas DGM-rate applies the
corresponding correction to the CTMC rate
\new{(Appendix~\ref{sec:appendix-methods}).}
\section{Results}
\label{sec:results}

\subsection{Toy benchmark}
\label{sec:toy}
We first use a discrete two-moons benchmark with a closed-form target
conditional to study side-property distortion under controlled correlations
(Appendix~\ref{sec:appendix-data-toy}). The grid contains a binary target
$C_1$ and a correlated continuous side property $C_2$; label noise $\alpha$
controls their correlation. At $\gs=1$, we measure target attainment by
$\E[C_1]$ and side-property distortion by $D_{C_2\mid C_1}$, the
total-variation distance between the generated and exact $C_2\mid C_1{=}1$
distributions (Eqs.~\eqref{eq:toy-ec1} and~\eqref{eq:toy-dc2}). Training details
are provided in Appendix~\ref{sec:appendix-toy-training}.

\new{With clean labels, guided methods attain similar target scores, although
predictor-guided methods show less side-property distortion
(Table~\ref{tab:toy-sweep}). As label noise increases, the distortion gap
widens, while classifier-free methods exceed the exact conditional in
$\E[C_1]$, possibly reflecting greater concentration on the target-associated
component. These results suggest that higher target attainment does not
necessarily imply better side-property fidelity.}

\begin{table}[t]
\centering
\scriptsize
\begin{tabular}{@{}lcccccc@{}}
\toprule
& \multicolumn{2}{c}{Clean ($\alpha{=}0$)} & \multicolumn{2}{c}{Soft ($\alpha{=}0.1$)}
& \multicolumn{2}{c}{Coarse ($\alpha{=}0.3$)} \\
\cmidrule(lr){2-3}\cmidrule(lr){4-5}\cmidrule(lr){6-7}
Method & $\E[C_1]$ & $D_{C_2\mid C_1}\downarrow$ & $\E[C_1]$ & $D_{C_2\mid C_1}\downarrow$
& $\E[C_1]$ & $D_{C_2\mid C_1}\downarrow$ \\
\midrule
exact conditional & 0.999 & 0 & 0.813 & 0 & 0.586 & 0 \\
uncond & 0.472 & 0.314 & 0.478 & 0.257 & 0.489 & 0.148 \\
\midrule
\multicolumn{7}{@{}l}{\emph{classifier-free family}} \\
Logit-CFG & 0.988 & 0.098 & 0.895 & 0.120 & 0.685 & 0.190 \\
D-CFG & 0.991 & 0.093 & 0.895 & 0.122 & 0.690 & 0.186 \\
PFG & 0.988 & 0.082 & 0.894 & 0.131 & 0.689 & 0.215 \\
\midrule
\multicolumn{7}{@{}l}{\emph{predictor-guided family}} \\
PG-rate / DGM-rate & 0.992 & 0.063 & 0.799 & 0.061 & 0.573 & 0.054 \\
DGM-post & 0.997 & 0.066 & 0.815 & 0.079 & 0.577 & 0.057 \\
\bottomrule
\end{tabular}
\caption{Toy benchmark at $\gs=1$, with $n=2000$ samples per method and noise
level and $64$ Euler steps. PG-rate and DGM-rate coincide at $\gs=1$ and are
averaged into one row. See Appendix Figures~\ref{fig:toy-methods-g1}--
\ref{fig:toy-sweep} for the corresponding density plots and guidance-strength
sweep.}
\label{tab:toy-sweep}
\end{table}

\subsection{Mechanistic analysis of learned log-ratio signals}
\label{sec:mechanistic}
\subsubsection{Error magnitude and directional alignment with the oracle}
We select Logit-CFG and DGM-post as representative posterior-level
formulations. At $\gs=1$, both target the same posterior
$p(x_1^i=a\mid x_t,y{=}1)$, allowing us to compare their learned corrections
directly (Eqs.~\eqref{eq:main-cfg} and~\eqref{eq:main-dgmpost}). Under the
masking path, we enumerate the $2\times33=66$ one-coordinate-revealed states
of the 2D grid at three time points ($t\in\{0.2,0.5,0.8\}$), yielding
$n=66\times3=198$ state-time cases without additional sampling noise. Here
$p^\star$ and $q^\star$ denote the oracle unconditional and target
posteriors (Appendix~\ref{sec:appendix-oracle}). To compare the two methods in
a common space, we express their multiplicative corrections as log-ratio vectors:
\begin{equation}\label{eq:g-def}
  \ell_{\star,s}=\log\frac{q^\star_s}{p^\star_s},
  \quad
  \ell_{\text{CFG},s}=\log\frac{q_{\theta,c,s}}{p_{\theta,\varnothing,s}},
  \quad
  \ell_{\text{DGM},s}=\log h_{\theta,s}.
\end{equation}

\begin{wraptable}[11]{r}{0.46\linewidth}
\vspace{-1.2\baselineskip}
\centering
\scriptsize
\begin{tabular}{@{}cccc@{}}
\toprule
Method & KL$(q^\star\Vert q)\downarrow$ & $\|g-g^\star\|\downarrow$
& $\cos(g,g_\star)\uparrow$ \\
\midrule
\multicolumn{4}{c}{\emph{clean}} \\
Logit-CFG & 0.680 & 3.13 & 0.431 \\
DGM-post  & 0.226 & 0.76 & 0.592 \\
\multicolumn{4}{c}{\emph{soft}} \\
Logit-CFG & 0.740 & 7.84 & 0.431 \\
DGM-post  & 0.199 & 1.23 & 0.494 \\
\multicolumn{4}{c}{\emph{coarse}} \\
Logit-CFG & 0.457 & 4.34 & 0.441 \\
DGM-post  & 0.183 & 0.52 & 0.488 \\
\bottomrule
\end{tabular}
\caption{Posterior and log-ratio agreement with the oracle. Norm and cosine
comparisons use only the shared support of the oracle unconditional and target
posteriors.}
\label{tab:oracle}
\end{wraptable}

For vector metrics, we remove token-independent offsets by mean-centering each
state-wise log-ratio vector:
$g_{m,s}=\ell_{m,s}-V^{-1}(\mathbf{1}^{\mathsf T}\ell_{m,s})\mathbf{1}$,
$m\in\{\star,\text{CFG},\text{DGM}\}$.

DGM-post more closely matches the oracle in correction error, directional
alignment, and posterior KL at every noise level (Table~\ref{tab:oracle}). Its
separate base posterior and guidance head permit an oracle ablation, which
indicates that the residual error is dominated by the shared base denoiser
rather than the guidance head (Appendix~\ref{sec:appendix-oracle-ablation}).

\subsubsection{Shared and state-specific components}
We stack the vectors $g_{m,s}$ as rows of
$G_m\in\mathbb R^{n\times V}$ and decompose
them into a state-shared mean correction and a state-specific residual:
\begin{equation}\label{eq:split-def}
  \mu_m=n^{-1}G_m^\top\mathbf 1,\quad
  R_m=G_m-\mathbf 1\mu_m^\top,\quad
  \phi_{\mathrm{shared},m}=\frac{n\lVert\mu_m\rVert^2}{\lVert G_m\rVert_F^2}.
\end{equation}

Here $\mu_m$ and $R_m$ are the state-shared and state-specific components,
respectively, and $\phi_{\mathrm{shared},m}$ is the shared component's fraction
of the total squared norm. We compare each component with the oracle by
direction and magnitude using
$\rho_{\text{mean}}=\cos(\mu_m,\mu_\star)$,
$\rho_{\text{detail}}=\langle R_m,R_\star\rangle_F/(\lVert R_m\rVert_F
\lVert R_\star\rVert_F)$, and
$\lVert\mu_m\rVert/\lVert\mu_\star\rVert$.

\begin{wraptable}[14]{r}{0.52\linewidth}
\vspace{-1.2\baselineskip}
\centering
\scriptsize
\begin{tabular}{@{}lrrrr@{}}
\toprule
Method & $\rho_{\text{mean}}\uparrow$ & $\lVert\mu_m\rVert/\lVert\mu_\star\rVert$
& $\rho_{\text{detail}}\uparrow$ & $\phi_{\mathrm{shared}}$ \\
\midrule
\emph{clean} & & & & 0.071 \\
Logit-CFG & 0.803 & 1.77 & 0.466 & 0.152 \\
DGM-post  & 0.984 & 0.96 & 0.954 & 0.088 \\
\emph{soft} & & & & 0.181 \\
Logit-CFG & 0.860 & 4.30 & 0.718 & 0.273 \\
DGM-post  & 0.962 & 1.05 & 0.853 & 0.179 \\
\emph{coarse} & & & & 0.181 \\
Logit-CFG & 0.883 & 5.65 & 0.724 & 0.259 \\
DGM-post  & 0.969 & 1.04 & 0.868 & 0.190 \\
\bottomrule
\end{tabular}
\caption{State-shared/state-specific decomposition, splitting direction from
magnitude in each component. The first line of each noise block reports the
oracle $\phi_{\mathrm{shared}}$ in the last column.}
\label{tab:oracle-split}
\end{wraptable}

Separating direction from magnitude locates the difference
(Table~\ref{tab:oracle-split}). In this toy setting, Logit-CFG's shared
correction points roughly toward the oracle ($\rho_{\text{mean}}=0.80$--$0.88$)
but is $1.8$--$5.7$ times larger. Its state-specific residual is less aligned
($\rho_{\text{detail}}=0.47$--$0.72$), and it assigns a larger fraction of its
correction to the shared component ($\phi_{\mathrm{shared}}=0.152$--$0.273$
versus $0.071$--$0.181$ for the oracle). DGM-post is closer in both directions
($\rho_{\text{mean}}=0.96$--$0.98$; $\rho_{\text{detail}}=0.85$--$0.95$), shared
magnitude (within $5\%$), and $\phi_{\mathrm{shared}}$ (within $0.02$ at every
noise level).

Despite targeting the same ideal posterior, DGM-post achieves lower posterior
KL and closer agreement with the oracle log-ratio, whereas Logit-CFG allocates
more guidance energy to the shared component. These differences may reflect
their parameterizations: DGM-post directly learns a noisy-state density-ratio,
whereas Logit-CFG forms the same signal by subtracting conditional and
unconditional denoiser outputs.

\subsection{MPRA library}
\label{sec:fixed50}
We evaluate the methods on an MPRA library with measured MRL
\citep{sample2019human} and ViennaRNA MFE
\citep{lorenz2011viennarna}. The joint target is
$y=1\{\mathrm{MRL}\ge p_{80}^{\mathrm{MRL}}\wedge
\mathrm{MFE}\ge p_{80}^{\mathrm{MFE}}\}$, where $p_{80}^{m}$ denotes the
full-library 80th percentile of metric $m$ (Appendix~\ref{sec:appendix-data-fixed50}).
We define the hit rate as the fraction of generated sequences satisfying the
specified threshold(s).
For each method $g$, metric $m$, and guidance strength $\gs$, let
$p_{g,m}^{(\gs)}$ denote the empirical distribution of generated metric values;
$p_{\mathrm{target},m}$ and $p_{\mathrm{all},m}$ denote the corresponding
distributions for the real target subset and full library, respectively. We
compare these distributions using normalized Wasserstein-1 distance
(Figure~\ref{fig:architecture}\textbf{c}):

\begin{equation}\label{eq:nw1}
  \mathrm{NW}_1^{(\gs)}(g,m)
  =
  \frac{
    W_1\big(p_{g,m}^{(\gs)},p_{\mathrm{target},m}\big)
  }{
    W_1\big(p_{\mathrm{all},m},p_{\mathrm{target},m}\big)
  }.
\end{equation}

For the joint MRL--MFE target, PG-rate achieves the highest hit rate
(\new{$30.2\%$}), while classifier-free methods also reach
\new{$25.2$--$25.5\%$}, well above the real-library rate of $6.4\%$.
\new{Predictor-guided methods more closely match the target subset (mean
normalized $W_1$: $27$--$30\%$ versus approximately $43\%$;
Table~\ref{tab:fixed50-main}), showing that hit rates alone do not capture
distributional fidelity.}

\begin{table}[H]
\centering
\small
\setlength{\tabcolsep}{2.5pt}
\begin{tabular}{@{}l ccc ccc cccc c@{}}
\toprule
& \multicolumn{3}{c}{Hit rate (\%)} & \multicolumn{3}{c}{Means}
& \multicolumn{4}{c}{Normalized $W_1$ (\%) $\downarrow$} & uAUG \\
\cmidrule(lr){2-4}\cmidrule(lr){5-7}\cmidrule(lr){8-11}
Method & Joint & MRL & MFE & MRL & MFE & GC & MRL & MFE & GC & mean & (\%) \\
\midrule
real (target) &  &  &  & 8.196 & $-3.890$ & 0.434 & 0 & 0 & 0 & 0 & 0.48 \\
real (all) & 6.4 & 20.0 & 20.3 & 6.474 & $-8.791$ & 0.501 & 100 & 100 & 100 & 100 & 1.55 \\
uncond & \new{5.3} & \new{15.9} & 18.7 & \new{6.468} & $-8.933$ & 0.501 & \new{100} & 103 & 100 & 101 & 1.63 \\
\midrule
\multicolumn{12}{l}{\emph{classifier-free family}} \\
Logit-CFG & \new{25.5} & \new{40.2} & 53.9 & \new{7.005} & $-5.612$ & 0.420 & 69 & \textbf{37} & 24 & 43 & 1.12 \\
PFG & \new{25.2} & \new{39.6} & 53.8 & \new{7.006} & $-5.626$ & 0.422 & 69 & \textbf{37} & 23 & 43 & 1.09 \\
D-CFG & \new{25.2} & \new{39.6} & 53.8 & \new{7.006} & $-5.626$ & 0.422 & 69 & \textbf{37} & 23 & 43 & 1.09 \\
\midrule
\multicolumn{12}{l}{\emph{predictor-guided family}} \\
PG-rate / DGM-rate & \new{\textbf{30.2}} & \new{54.7} & \new{49.5} & \new{7.565} & $-5.932$ & 0.434 & \new{37} & 42 & \textbf{4} & \textbf{27} & 0.68 \\
DGM-post & \new{27.7} & \new{\textbf{55.0}} & 45.3 & \new{7.568} & $-6.211$ & 0.438 & \textbf{36} & 47 & 6 & 30 & \textbf{0.63} \\
\bottomrule
\end{tabular}
\caption{MPRA results at $\gs=1$, with $n=5000$ samples per guided method,
$20{,}000$ for uncond, and $50$ Euler steps. uAUG is the upstream-AUG 3-mer
frequency.
\new{MRL-derived metrics are averaged over five predictor folds; see
Appendix~\ref{sec:appendix-predictor-dep} for details. For joint distribution
analysis, see Appendix~\ref{sec:appendix-joint}.}}
\label{tab:fixed50-main}
\end{table}

\paragraph{Guidance strength.} To quantify the trade-off between target
attainment and sample quality, we sweep $\gs\in\{1,2,3\}$
(Table~\ref{tab:supp-sweep}; Figure~\ref{fig:fixed50-sweep}). At $\gs=3$,
classifier-free methods raise the joint hit rate to \new{$75$--$76\%$}, compared
with about $70\%$ for predictor-guided methods, but their mean normalized
$W_1$ reaches $98\%$ and invalid sequences account for $10$--$11\%$ of samples.
By contrast, predictor-guided methods keep invalidity below $0.5\%$ and mean
normalized $W_1$ below $43\%$ as $\gs$ increases, indicating greater stability
under extrapolation.

\paragraph{Throughput and scaffolded generation.} We define yield as the joint
hit rate per forward evaluation (Table~\ref{tab:supp-throughput}).
\new{At $\gs=1$, DGM-post has the highest cost-corrected yield ($13.87$),
favoring it over PG-rate when forward-evaluation cost matters.}
Guidance also remains effective when generation starts from a Kozak-like
scaffold containing the \texttt{GCCACC} motif \citep{kozak1987analysis}: both classifier-free and
predictor-guided methods increase MRL relative to the unguided baseline
(Figure~\ref{fig:supp-kozak}).

\section{Discussion and limitations}
\label{sec:limitations}
\new{HydraFlow provides a shared framework for comparing existing guidance methods.
On the primary benchmarks, DGM-post better preserved
side-property distributions than classifier-free guidance, offering a favorable
balance between fidelity and throughput.}
\new{Differences in training objectives, networks, and budgets make the
guidance intervention point's effect difficult to fully isolate.}
\new{Generalization across lengths, datasets, and cellular contexts requires
further study. Independent biological validation is also needed given reliance
on a learned MRL predictor and computational MFE.}

\clearpage
\nocite{*}
\begingroup
\expandafter\def\csname revisedbib@babendure2006control\endcsname{}
\expandafter\def\csname revisedbib@watt2025epigenetic\endcsname{}
\expandafter\def\csname revisedbib@zhang2023lineardesign\endcsname{}
\expandafter\def\csname revisedbib@eisenhut2020synthetic\endcsname{}
\let\originalbibitem\bibitem
\renewcommand{\bibitem}[2][]{%
  \color{black}\originalbibitem[#1]{#2}%
  \ifshowrevisions
    \ifcsname revisedbib@#2\endcsname\color{blue}\fi
  \fi}
\putbib[refs]
\endgroup
\end{bibunit}

\clearpage
\appendix

\section{Related work}
\label{sec:appendix-related}
\paragraph{Discrete generative models for biological sequences.}
Discrete flow matching~\citep{gat2024discrete,campbell2024generative} and masked
or absorbing-state discrete
diffusion~\citep{austin2021structured,sahoo2024simple,wang2024diffusion} now
supply common backbones for sequence design, with variants for
multi-objective peptide generation~\citep{tang2024novo}, latent-space RNA
control~\citep{huang2024latent}, and genomic sequence
modelling~\citep{stark2024dirichlet}. Prior design studies often emphasize
target means or hit rates, while providing less information about overshoot and
distortion in unconditioned properties.

\paragraph{Guidance in discrete state spaces.}
Classifier-free guidance~\citep{ho2022classifier}, exact rate-level
guidance~\citep{nisonoff2025unlocking}, posterior-level density-ratio
guidance~\citep{wan2025discrete}, related posterior
prediction guidance~\citep{rectorbrooks2024steering}, and simplified guidance for
masked diffusion~\citep{schiff2025simple}, theoretical analyses of guidance in
flow matching~\citep{feng2025guidance}, and property guidance for protein
generative models~\citep{xiong2026property,stocco2026steering} define the space we
compare. These studies differ in both guidance construction and model backbone,
making it difficult to isolate the effect of the intervention point from
differences in architecture and training.

\paragraph{5\('\)UTR prediction and design.}
Massively parallel reporter assays anchor ribosome-load prediction and
variant-effect modelling~\citep{sample2019human,karollus2021predicting}.
Prior UTR design studies include GAN-based generation
~\citep{barazandeh2023learning}, deep-learning-guided library optimization
~\citep{castillohair2024optimizing}, and multi-task autoencoder-based design
for m$^1\Psi$-modified vaccine UTRs~\citep{tang2024novel}.
UTR-LM uses a pretrained language model for 5\('\)UTR function prediction and
design~\citep{chu2023language}, whereas GEMORNA uses Transformer-based
generation for de novo mRNA UTR design~\citep{zhang2025deep}.

\section{Details on guidance methods}
\label{sec:appendix-methods}

\begin{table}[H]
\centering
\scriptsize
\resizebox{\linewidth}{!}{%
\begin{tabular}{@{}llllll@{}}
\toprule
Method & Name in source & Guided object & Extra network & Cost/step & Extrapolation\\
\midrule
\multicolumn{6}{@{}l}{\emph{classifier-free family}} \\
Logit-CFG & classifier-free guidance \citep{ho2022classifier} & posterior/logits & none & 2$\times$ fwd & yes \\
PFG & predictor-free guidance \citep{nisonoff2025unlocking} & CTMC rate & none & 2$\times$ fwd & yes \\
D-CFG & Discrete Classifier-Free Guidance \citep{schiff2025simple} & finite-step transition & none & 2$\times$ fwd & yes \\
\midrule
\multicolumn{6}{@{}l}{\emph{predictor-guided family}} \\
PG-rate & predictor guidance \citep{nisonoff2025unlocking} & CTMC rate & noisy-state predictor $G_\theta(\cdot,t)$ & $L{+}1$ fwd & yes \\
DGM-rate & discrete guidance matching \citep{wan2025discrete} & CTMC rate & density-ratio net $G_{\theta,\gs}(\cdot,t)$ & $L{+}1$ fwd & no$^\dagger$ \\
DGM-post & discrete guidance matching \citep{wan2025discrete} & endpoint posterior & density-ratio head $h_\theta$ & 2$\times$ fwd & heuristic$^\ddagger$ \\
\bottomrule
\end{tabular}
}%
\caption{Summary of the six guidance variants. The \texttt{Logit-},
\texttt{-rate}, and \texttt{-post} qualifiers are added here to make the
intervention points explicit and reduce name ambiguity. DGM-rate$^\dagger$ does not
provide sampling-time extrapolation: an exact correction at a new $\gs$ requires a
predictor trained for the corresponding reward scale
\citep{wan2025discrete}, so we evaluate it only at $\gs=1$. $^\ddagger$DGM-post
likewise requires a reward-specific head for an exact new $\gs$; here we
reuse the $\gs=1$ head and apply its learned ratio as $h_\theta^\gs$, a
sampling-time heuristic.}
\label{tab:methods}
\end{table}

\subsection{PFG}
\citet{nisonoff2025unlocking} mix the off-diagonal \emph{rate}
geometrically:
\begin{equation}\label{eq:pfg}
  R_t^{i,(\gs)}(x_t,a\mid y) = \big[R_t^i(x_t,a\mid y)\big]^{\gs}\,
  \big[R_t^i(x_t,a)\big]^{1-\gs}, \qquad a\ne x_t^i,
\end{equation}
The diagonal rate is set to the negative sum of the off-diagonal rates so that
each row sums to zero.

\subsection{Logit-CFG}
Standard CFG \citep{ho2022classifier} first combines the conditional and
unconditional denoiser logits:
\begin{equation}\label{eq:logitcfg-post}
  \text{logits}_{\gs}^i = \text{logits}_{\text{uncond}}^i + \gs \,
  (\text{logits}_{\text{cond}}^i - \text{logits}_{\text{uncond}}^i).
\end{equation}
After softmax, this is equivalently a geometric interpolation of the
conditional and unconditional posteriors:
\begin{equation}\label{eq:logitcfg}
  p_\gs^i(a\mid x_t) = \frac{\big[p_t^i(a\mid x_t,y)\big]^{\gs}\,
  \big[p_t^i(a\mid x_t)\big]^{1-\gs}}
  {\sum_{b\in\mathcal V}\big[p_t^i(b\mid x_t,y)\big]^{\gs}\,
  \big[p_t^i(b\mid x_t)\big]^{1-\gs}}.
\end{equation}
The resulting posterior is then used in the masking-path rate construction.
This equivalence follows because softmax is invariant to additive logit
constants. Like PFG and D-CFG, Logit-CFG requires two denoiser evaluations per
step and no additional trained network.

\subsection{D-CFG}
We include a D-CFG-style transition-level adaptation inspired by
\citet{schiff2025simple}. Their discrete-diffusion method geometrically mixes
one-step denoising distributions; we apply the analogous operation to
HydraFlow's finite-step Euler \new{transition kernels}, including the $h$-dependent
self-transition mass:
\begin{equation}\label{eq:dcfg}
  P_t^{h,i,(\gs)}(a\mid x_t) \;\propto\;
  \big[P_t^{h,i}(a\mid x_t,y)\big]^{\gs}\,\big[P_t^{h,i}(a\mid x_t)\big]^{1-\gs},
\end{equation}
with
\begin{equation}\label{eq:euler}
  P_t^{h,i}(a\mid x_t,\cdot) = \delta_{x_t^i}(a) + h\,R_t^i(x_t,a\mid\cdot).
\end{equation}
In the small-step limit, geometric mixing of
$P_t^{h,i}=\delta+hR_t^i$ yields the same off-diagonal rate mixture as
PFG.

\subsection{PG-rate}
\citet{nisonoff2025unlocking}'s classifier guidance trains an external
noisy-state predictor $G_\theta(x,t)\approx p(y{=}1\mid x_t{=}x)$ and reweights the
rate by a likelihood-ratio power,
\begin{equation}\label{eq:pg}
  R_t^{(\gs)}(x_t,\tilde{x}\mid y) = R_t(x_t,\tilde{x})\cdot
  \left[\frac{G_\theta(\tilde{x},t)}{G_\theta(x_t,t)}\right]^{\gs},
  \qquad \tilde{x}=(x_t^{\setminus i},a),\ \tilde{x}\ne x_t .
\end{equation}
\subsection{DGM-rate}
\label{sec:appendix-dgmrate}
\citet{wan2025discrete} use the identical mechanism, but with a predictor
$G_{\theta,\gs}(x,t)\approx\E[r_\gs(x_1)\mid x_t{=}x]$ trained directly for a target
reward scale $\gs$, rather than the raw event probability
$G_\theta(x,t)\approx p(y{=}1\mid x)$ that PG-rate's predictor targets:
\begin{equation}\label{eq:dgmrate}
  R_t^{\mathrm{DGM}}(x_t,\tilde{x}\mid \gs) = R_t(x_t,\tilde{x})\cdot
  \frac{G_{\theta,\gs}(\tilde{x},t)}{G_{\theta,\gs}(x_t,t)},
  \qquad \tilde{x}=(x_t^{\setminus i},a),\ \tilde{x}\ne x_t .
\end{equation}
Unlike PG-rate, exact DGM-rate guidance at a new $\gs$ requires a predictor
trained for the corresponding reward scale \citep{wan2025discrete}, rather
than a sampling-time power applied to one predictor. For the hard binary
target used here, the reward targets collapse for every $\gs>0$, so one
network suffices. The binary-label optimum and its equivalence to PG-rate at
$\gs=1$ are given in Appendix~\ref{sec:appendix-dgmpost}; we report the
rate-level result under the PG-rate label in the main text.

\subsection{DGM-post}
\citet{wan2025discrete} correct the endpoint posterior directly using the
density ratio between the target and unguided data distributions. For the
conditional target $q_1(x)=p_1(x\mid y)$, this ratio is
\begin{equation}\label{eq:dgmpost-ratio}
  r(x_1)=\frac{q_1(x_1)}{p_1(x_1)}
  =\frac{p(y\mid x_1)}{p(y)}.
\end{equation}
For a candidate token $a$ at coordinate $i$, the corrected posterior is
\begin{equation}\label{eq:dgmpost}
  q_{1\mid t}^i(a\mid x_t) =
  \frac{\E\big[r(x_1)\mid x_1^i{=}a,\, x_t\big]}
  {\E\big[r(x_1)\mid x_t\big]}
  p_{1\mid t}^i(a\mid x_t) .
\end{equation}
By Bayes' rule, substituting Eq.~\eqref{eq:dgmpost-ratio} into
Eq.~\eqref{eq:dgmpost} yields the factor
$p(y\mid x_1^i{=}a,x_t)/p(y\mid x_t)$, so Eq.~\eqref{eq:dgmpost} recovers the
class-conditional posterior in Eq.~\eqref{eq:main-dgmpost}. The binary-label Bregman implementation and
the corresponding training objective are described in
Appendix~\ref{sec:appendix-dgmpost}.

\subsection{Binary-label Bregman loss for density-ratio guidance}
\label{sec:appendix-dgmpost}

To compare classifier-free and density-ratio guidance under a common target,
we use a binary target for all methods, defining
$q_1(x)=p_1(x\mid y{=}1)$. The desired endpoint ratio is therefore
$r(x_1)=p(y{=}1\mid x_1)/p(y{=}1)$.

\paragraph{Binary-label Bregman loss.}
We train the guidance head with the sample-level target $y/\bar y$, where
$\bar y=\E[y]$; this target is unbiased because
$\E[y/\bar y\mid x_1]=r(x_1)$. Let
$H_\theta^i(a,x_t,t)=\exp(h_\theta^i(a,x_t,t))>0$ be the
positive guidance head. With $F(u)=u\log u$, the generalized-KL Bregman
divergence satisfies
\begin{equation}\label{eq:bregman}
  D_F(u\Vert v)=F(u)-F(v)-F'(v)(u-v)
  =v-u\log v+C(u).
\end{equation}
Dropping the term independent of $\theta$, the loss used in our implementation
is
\begin{equation}\label{eq:dgm-loss}
  \mathcal L_{\mathrm{post}}(\theta)=
  \E\!\left[\sum_{i=1}^{L}\left\{
  \exp\!\big(h_\theta^i(x_1^i,x_t,t)\big)
  -\frac{y}{\bar y}h_\theta^i(x_1^i,x_t,t)\right\}\right].
\end{equation}
For the scalar DGM-rate head, write
$G_\theta(x_t,t)=\exp(g_\theta(x_t,t))>0$. Minimizing the same loss yields
\begin{equation}\label{eq:rate-shared}
  G_\theta^\star(x_t,t)
  = \frac{\E[y\mid x_t,t]}{\E[y]}
  = \frac{p(y{=}1\mid x_t,t)}{p(y{=}1)} .
\end{equation}
The constant normalizer cancels in the rate ratio, so DGM-rate and PG-rate
coincide at $\gs=1$ for the optimal shared predictor.
The clean token $x_1^i$ selects the candidate term trained at coordinate $i$.
The loss is minimized by
\begin{equation}\label{eq:hstar}
  H_{\theta}^{i,\star}(a,x_t,t)=
  \frac{\E[y\mid x_1^i{=}a,x_t,t]}{\bar y}
  =\frac{p(y{=}1\mid x_1^i{=}a,x_t,t)}{p(y{=}1)}.
\end{equation}
Normalizing $H_{\theta}^{i,\star}p_{1\mid t}^i$ over $a$ recovers
Eq.~\eqref{eq:main-dgmpost}. For deterministic labels,
$\E[y\mid x_1]=y(x_1)$; for the noisy-label toy, the conditional expectation
in Eq.~\eqref{eq:hstar} absorbs the label noise.

At sampling time we use
$q_{1\mid t}^i(a\mid x_t)\propto
\exp(\gs h_\theta^i(a,x_t,t))p_{1\mid t}^i(a\mid x_t)$.
With an exact base denoiser and the optimal head, $\gs=1$ recovers the target
posterior. Reusing this head at $\gs\ne1$ is a sampling-time heuristic, whereas
exact DGM guidance for a new powered ratio requires retraining for that ratio.

\section{Toy benchmark details}
\label{sec:appendix-toy}
This appendix covers the synthetic benchmark of Sections~\ref{sec:toy}
and~\ref{sec:mechanistic}: how the data and its target are constructed, how
the four toy networks are trained, and how the exact-oracle comparison is
set up.

\subsection{Toy (2D moons) benchmark}
\label{sec:appendix-data-toy}
We construct the toy benchmark by discretizing a two-moons density $p(x)$ on
the $33\times33$ grid $\mathcal
X=\{0,\dots,32\}^2$. Its upper and lower components, $\mathcal
X_{\text{upper}}$ and $\mathcal X_{\text{lower}}$, have equal probability
under $p$. Each state $x=(x^1,x^2)$ receives a binary target property $C_1$
by assigning its component identity and then flipping the label with
probability $\alpha$,
\begin{equation}\label{eq:toy-label}
  C_1 = \begin{cases} 0+B & x\in\mathcal X_{\text{upper}}, \\
  1-B & x\in\mathcal X_{\text{lower}}, \end{cases}
  \qquad B\sim\mathrm{Bernoulli}(\alpha),
\end{equation}
and a continuous side property $C_2=(x^1-16)/16\in[-1,1]$, its horizontal
position. Thus $\alpha$ controls the correlation between the target and side
properties. Equal component mass gives a closed-form target conditional; for
$C_1=0$,
\begin{equation}\label{eq:toy-cond}
  p^\star(x\mid C_1{=}0) = \begin{cases} 2(1-\alpha)\,p(x) & x\in\mathcal X_{\text{upper}}, \\
  2\alpha\,p(x) & x\in\mathcal X_{\text{lower}}, \\ 0 & \text{otherwise,}\end{cases}
\end{equation}
and the $C_1=1$ conditional follows symmetrically. Since $C_2$ reads off the
first coordinate, it takes the $33$ values $u_k=(k-16)/16$, and summing
Eq.~\eqref{eq:toy-cond} over the states sharing each value gives the true
side-property distribution given the target class,
\begin{equation}\label{eq:toy-c2-marginal}
  p^\star_{C_2\mid C_1}(u\mid c)
  = \sum_{x\in\mathcal X} 1\{C_2(x)=u\}\;p^\star(x\mid C_1{=}c).
\end{equation}
Writing $\hat p_{C_2\mid C_1}(\cdot\mid c)$ for the same histogram taken over
a method's generated pool, the distortion reported in Section~\ref{sec:toy} is the
total-variation distance between the two,
\begin{equation}\label{eq:toy-dc2}
  D_{C_2\mid C_1}(c) = \frac12\sum_{k=0}^{32}
  \Big|\hat p_{C_2\mid C_1}(u_k\mid c) - p^\star_{C_2\mid C_1}(u_k\mid c)\Big| ,
\end{equation}
so $0$ means the generated side-property distribution matches the one implied
by conditioning on the target, and $1$ means disjoint support. We report
$c=1$, the guided class.

Target attainment is scored on the same samples as the expected target label.
The label of Eq.~\eqref{eq:toy-label} is flipped with probability $\alpha$, so
a state carries $C_1{=}1$ with probability $1-\alpha$ on the component the
guided class selects and with probability $\alpha$ on the opposite one, giving
\begin{equation}\label{eq:toy-ec1}
  \E[C_1] = \frac1N\sum_{k=1}^{N}\E\big[C_1\mid\hat x_k\big],
  \qquad
  \E[C_1\mid x] = \begin{cases}
    1-\alpha & x\in\mathcal X_{\text{lower}}, \\
    \alpha & x\in\mathcal X_{\text{upper}},
  \end{cases}
\end{equation}
over the $N$ generated states $\hat x_k$. Because the labels are noisy, the
exact conditional has reference value
$\E[C_1]^{\star}=(1-\alpha)^2+\alpha^2$ (namely $1$, $0.82$, and $0.58$ at
the three noise levels); matching this conditional, rather than maximizing
$\E[C_1]$, is therefore the goal.

The figures below pair $D_{C_2\mid C_1}$ with a target-attainment measure on
the same scale, the total-variation distance between the generated joint
distribution and the exact class conditional over the whole grid,
\begin{equation}\label{eq:toy-tv}
  \mathrm{TV}(c) = \frac12\sum_{x\in\mathcal X}
  \big|\hat p(x) - p^\star(x\mid C_1{=}c)\big| .
\end{equation}
The two separate the axes a guided sampler can fail on: $\mathrm{TV}$ asks
whether the full conditional was reached, $D_{C_2\mid C_1}$ whether the side
property was distorted in reaching it.

\begin{figure}[tbp]
\centering
\includegraphics[width=\linewidth]{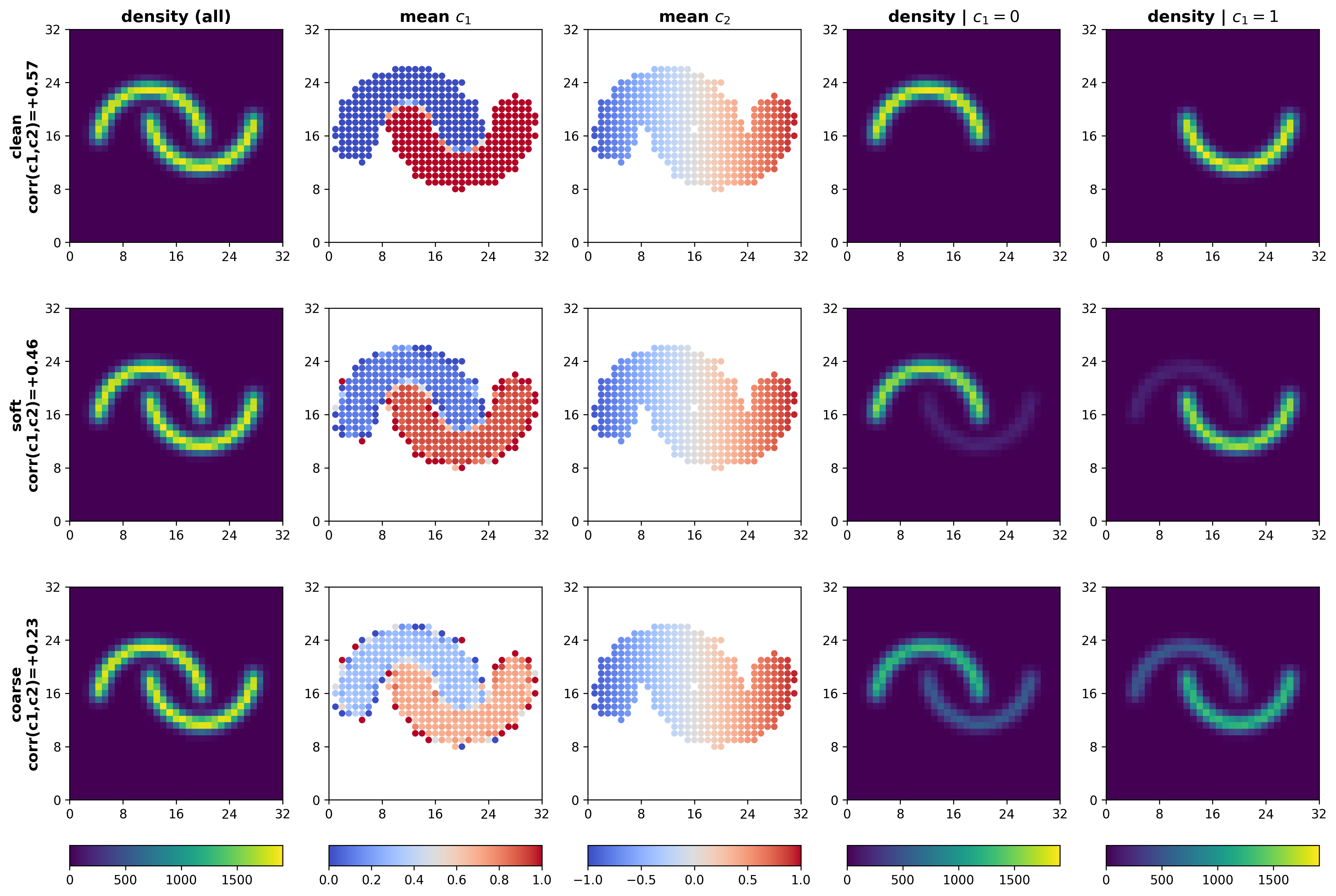}
\caption{Toy moons data: density, mean $C_1$/$C_2$ fields, and
class-conditional densities at three label-noise levels.
corr($C_1,C_2$) falls from $+0.57$ (clean) to $+0.23$ (coarse) as $\alpha$
grows.}
\label{fig:toy-data}
\end{figure}

\begin{figure}[tbp]
\centering
\includegraphics[width=\linewidth]{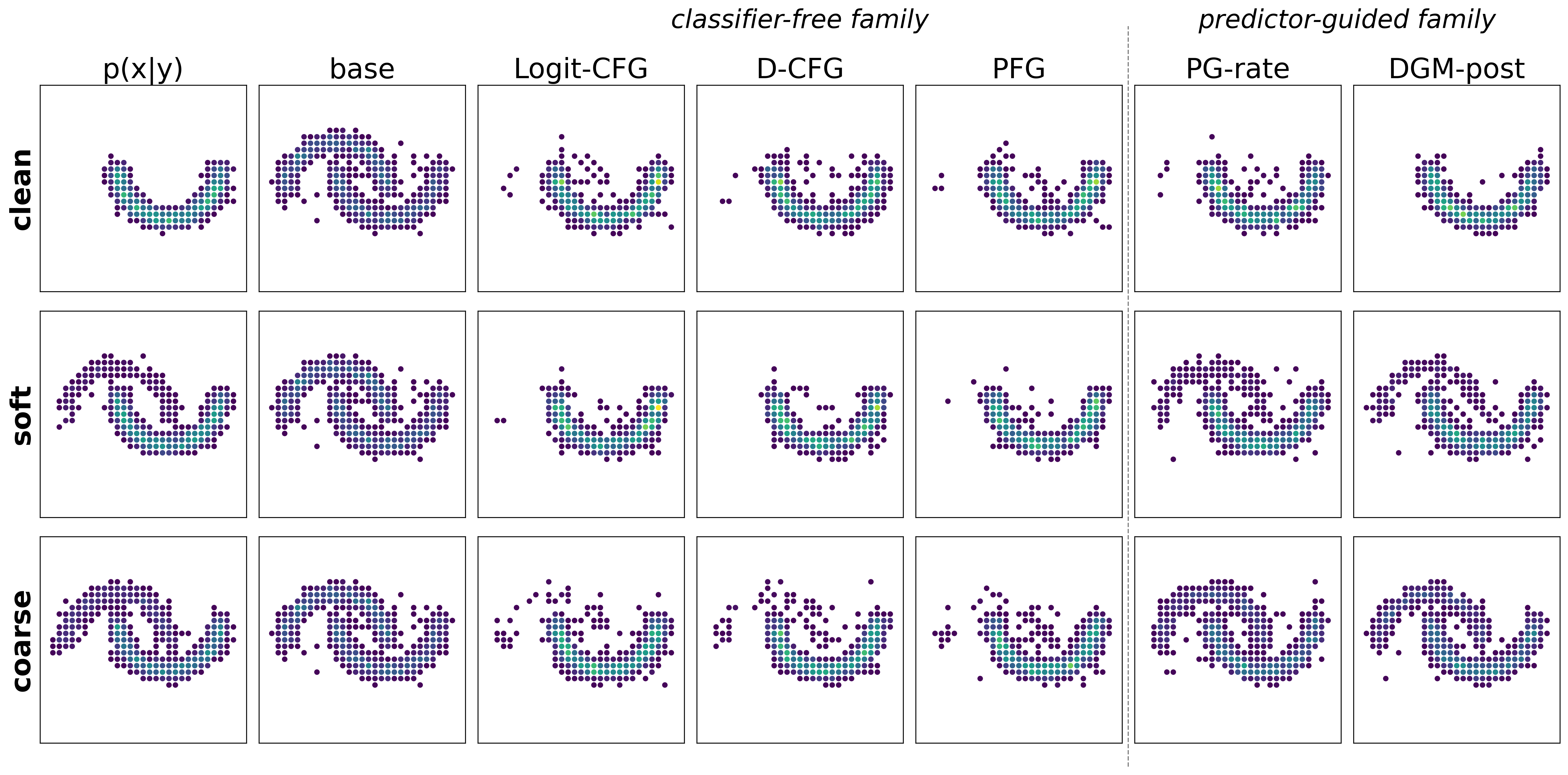}
\caption{Guided methods vs.\ the true conditional $p(x\mid y)$ at
$\gs=1$, the plain-conditional point, across three label-noise levels.}
\label{fig:toy-methods-g1}
\end{figure}

\begin{figure}[tbp]
\centering
\includegraphics[width=\linewidth]{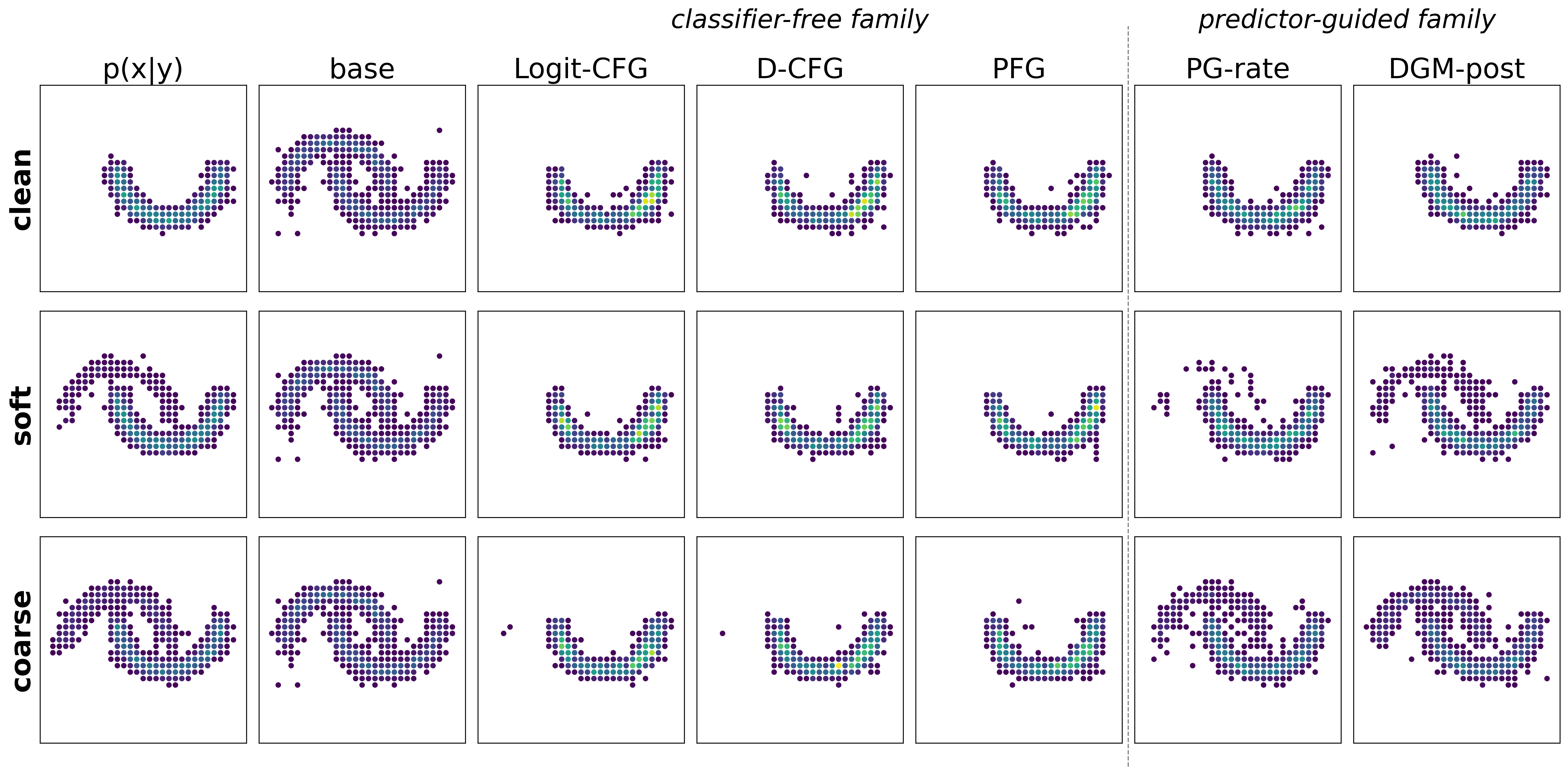}
\caption{Guided methods vs.\ the true conditional $p(x\mid y)$ at the
extrapolated point $\gs=2$, across three label-noise levels.}
\label{fig:toy-methods}
\end{figure}

\begin{figure}[tbp]
\centering
\includegraphics[width=0.85\linewidth]{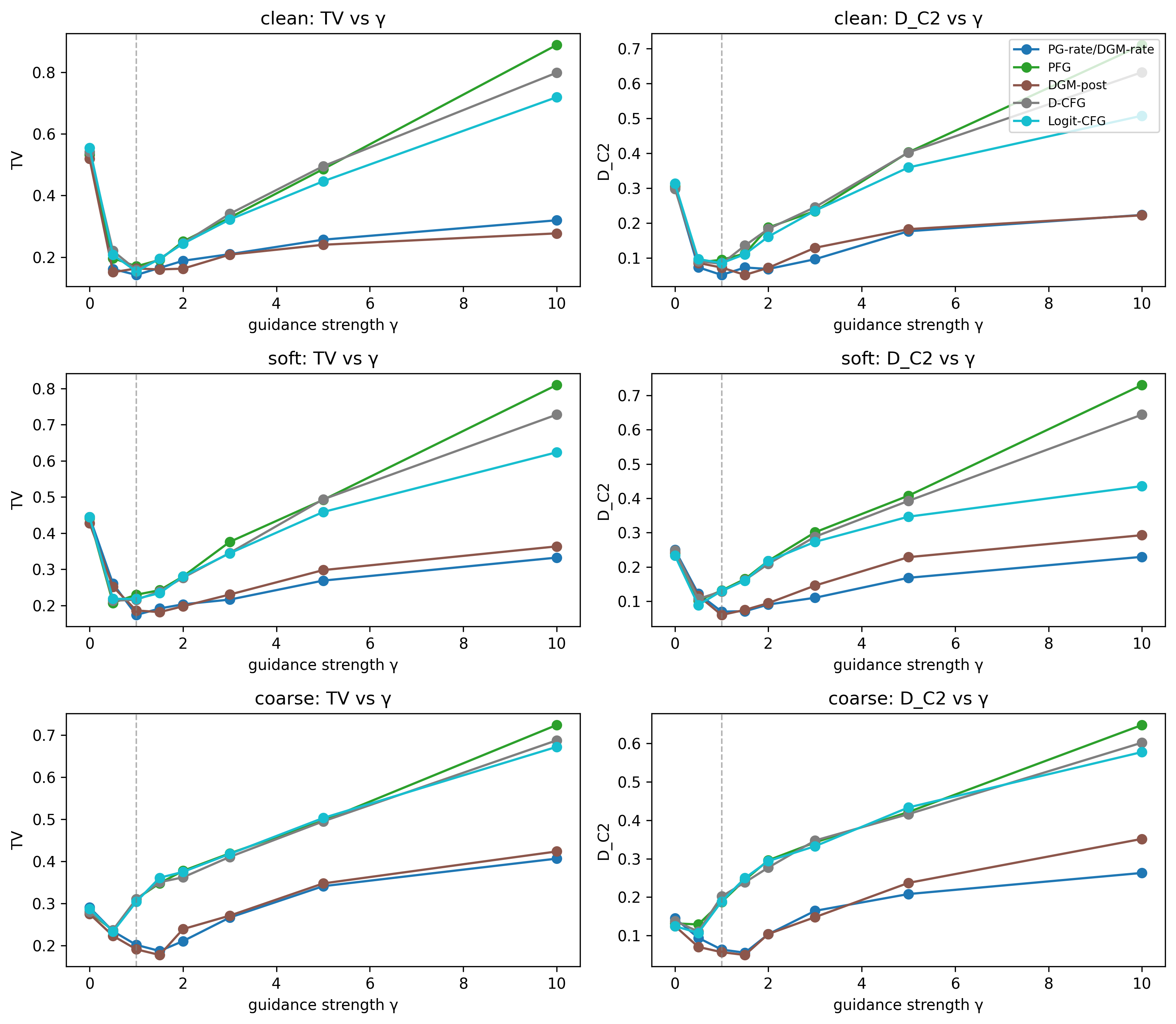}
\caption{Toy guidance-strength sweep for $\mathrm{TV}(1)$ and
$D_{C_2\mid C_1}$, where $c=1$ is the guided target class. Predictor-guided
family (blue/brown) stays flat past $\gs=1$ on both axes; the classifier-free
family (green/gray/cyan) degrades sharply.}
\label{fig:toy-sweep}
\end{figure}

Figure~\ref{fig:toy-data} shows the resulting densities and label fields at
each noise level. Figure~\ref{fig:toy-methods-g1} compares all six methods
against the true conditional at the plain-conditional point $\gs=1$ and
Figure~\ref{fig:toy-methods} redraws the same comparison at $\gs=2$.
Figure~\ref{fig:toy-sweep} reports
$\mathrm{TV}$ and $D_{C_2\mid C_1}$ across the sampled guidance strengths
(Eqs.~\eqref{eq:toy-dc2} and~\eqref{eq:toy-tv}).

\subsection{Toy model architectures and training convergence}
\label{sec:appendix-toy-training}
\begin{figure}[tbp]
\centering
\includegraphics[width=\linewidth]{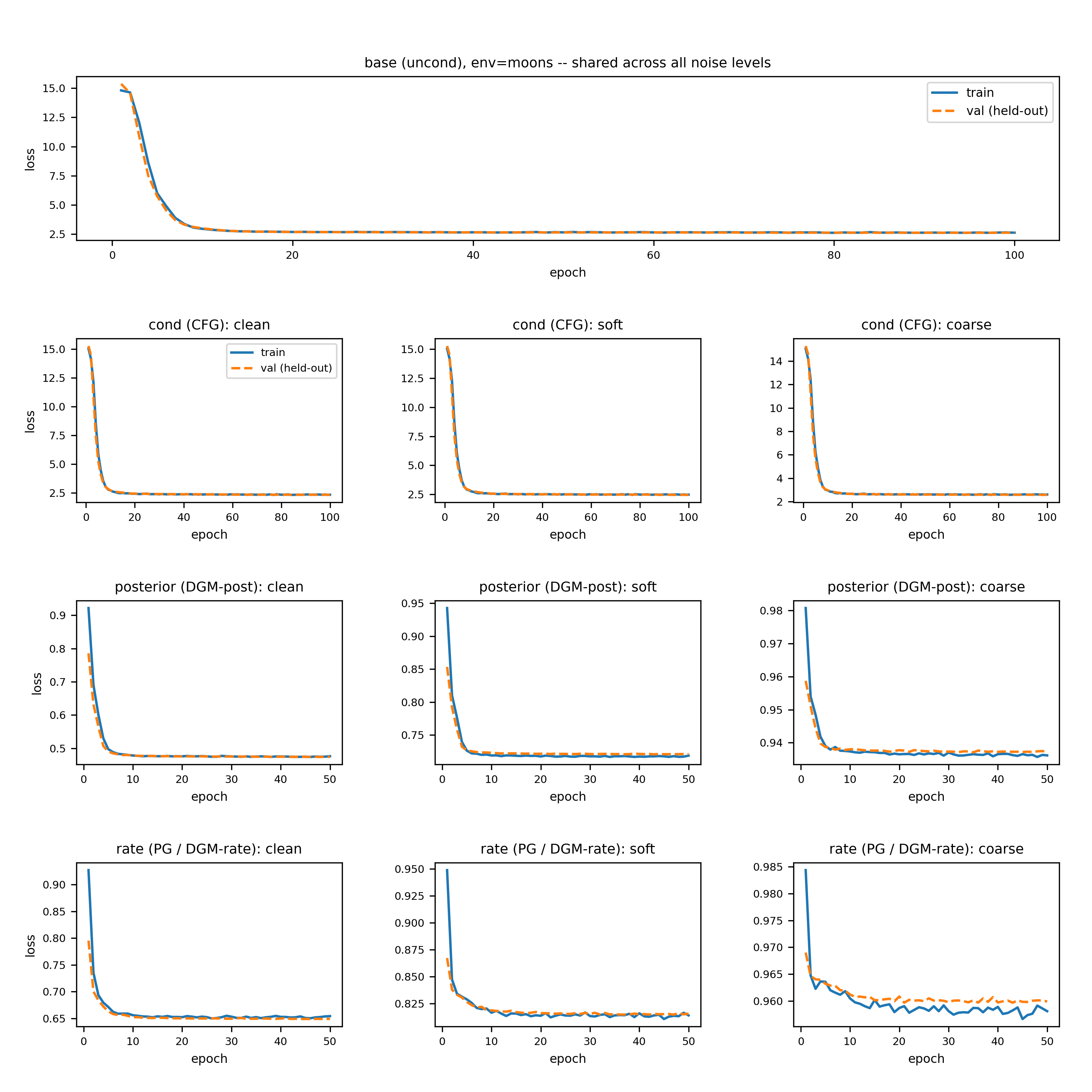}
\caption{Train vs.\ held-out validation loss for all four toy networks
(base, Logit-CFG's conditional branch, DGM-post, PG-rate/DGM-rate) across the
three label-noise levels.}
\label{fig:training-curves}
\end{figure}

All four toy networks share the same backbone capacity: token and scalar
time embeddings feeding a width-256 MLP (four linear layers with SiLU
activations):
\begin{itemize}
 \item \textbf{base} ($p_{1\mid t}$, unconditional, shared across all three
 label-noise levels): output head reshaped to per-coordinate vocabulary
 logits.
 \item \textbf{Logit-CFG's conditional branch}: the same backbone plus a
 learned condition embedding for $c_1$, replaced by a learned null vector
 when the condition is dropped (probability $p_{\text{drop}}=0.1$) -- one
 network provides both the conditional and unconditional branch.
 \item \textbf{DGM-post}: identical backbone/output shape to base (per-
 coordinate, per-candidate log-values $h_\theta^i(a,x,t)$), trained with the
 Bregman loss of \S\ref{sec:appendix-dgmpost} instead of cross-entropy.
 \item \textbf{PG-rate~/~DGM-rate}: identical backbone but a single pooled scalar
 output ($G_\theta(x,t)$), not per-coordinate.
\end{itemize}
Training uses Adam~\citep{kingma2015adam} (lr$=10^{-4}$, batch 2048) on $10^5$ toy sequences (moons
$+$ noisy $C_1$; \S\ref{sec:appendix-data-toy}); base and Logit-CFG train for
100 epochs, DGM-post and PG-rate/DGM-rate for 50.
Figure~\ref{fig:training-curves} shows train and held-out validation loss for
all four networks at all three label-noise levels. Train and validation curves
remain close throughout, and all runs reach a plateau before training ends.

\subsection{Exact-oracle posterior analysis}
\label{sec:appendix-oracle}
This appendix gives the construction behind Section~\ref{sec:mechanistic}.

\paragraph{Time-independent exact posterior.} Under the masking path, a
revealed coordinate carries its clean value exactly, whereas a masked
coordinate carries no additional information. Thus,
\begin{equation}\label{eq:oracle-tindep}
  p_{1\mid t}(x_1\mid x_t)
  = p_1\!\left(x_1\ \middle|\ x_1^i=x_t^i
  \ \text{for all }i\text{ with }x_t^i\ne\mathbbm{m}\right),
\end{equation}
which involves neither $t$ nor $\kappa_t$. The fully revealed pattern leaves
no masked coordinate to correct, whereas the all-masked pattern provides only
one state with no revealed context. We therefore focus on the nontrivial
one-coordinate-revealed pattern: $2\times33=66$ states evaluated at
$t\in\{0.2,0.5,0.8\}$, giving $n=198$ state-time cases.

\paragraph{Reference distributions.} We estimate $p_1$ from a
$N=2\times10^5$-sample grid histogram and obtain $q_1$ by the component
reweighting in Eq.~\eqref{eq:toy-cond}. We then enumerate the posterior
conditional exactly for this empirical reference; the reference histogram
itself has finite-sample estimation noise. For a coordinate $i$ revealed to
value $v$ and a remaining configuration $z\in\mathcal V^{L-1}$,
\begin{equation}\label{eq:oracle-marginal}
  p^\star\big(x_1^{\setminus i}=z\mid x_1^i{=}v\big)
  = \frac{p_1\big(x_1^i{=}v,\ x_1^{\setminus i}=z\big)}
         {\sum_{z'\in\mathcal V^{L-1}}
          p_1\big(x_1^i{=}v,\ x_1^{\setminus i}=z'\big)},
\end{equation}
and $q^\star$ is obtained analogously from $q_1$.

\paragraph{Support and leakage.} We compare the log-ratio vectors of
Eq.~\eqref{eq:g-def} on the shared support
$\mathcal A(x_t)=\{a\in\mathcal V:p^\star(a\mid x_t)>0,\ q^\star(a\mid x_t)>0\}$.
Each vector is
mean-centered within $\mathcal A$, and the KL sums only over candidates with
$q^\star>0$. At $\alpha=0$, this excludes the opposite moon because the
target conditional has zero mass there.

To quantify mass excluded from these comparisons, let $s$ index a state-time
case and define the leaked mass of method $m$ as
\begin{equation}\label{eq:oracle-leak}
  \operatorname{Leak}_{m,s}
  = \sum_{a\notin\mathcal A_s}q_{m,s}(a),
\end{equation}
where $q_{m,s}$ is the method's guided posterior over the masked coordinate.
Here $\mathcal A_s=\mathcal A(x_{t,s})$ is the shared oracle support for case
$s$.
We report the uniform average of Eq.~\eqref{eq:oracle-leak} over the
$n=198$ cases. At $\gs=1$,
the mean leaked mass is $0.270$ for Logit-CFG and $0.087$ for DGM-post at
the clean level. At the two noisy levels, the corresponding
Logit-CFG/DGM-post values are $0.056/0.072$ and $0.061/0.067$.

\subsubsection{Error attribution in DGM-post}
\label{sec:appendix-oracle-ablation}
DGM-post factorizes into a base model times a guidance head, so either factor
can be replaced by its exact counterpart; Logit-CFG admits no such split, since
one fused network supplies both branches. Table~\ref{tab:oracle-ablation}
shows that, at the two noisy levels, replacing the base reduces KL to
$0.002$--$0.006$, whereas replacing only the guidance head leaves KL at about
$0.052$. This pattern suggests that the shared base denoiser contributes most
of the residual error under noisy labels. The two substitutions are comparable
with clean labels, so the attribution is specific to the noisy-label cases.

\begin{table}[H]
\centering
\small
\begin{tabular}{@{}lr@{}}
\toprule
Combination & KL$(q^\star\Vert q)$, $\gs=1$ \\
\midrule
\multicolumn{2}{@{}l}{\emph{clean}} \\
learned base $+$ learned guidance (as reported) & 0.2255 \\
\emph{exact} base $+$ learned guidance & \textbf{0.0423} \\
learned base $+$ \emph{exact} guidance & 0.0487 \\
\multicolumn{2}{@{}l}{\emph{soft}} \\
learned base $+$ learned guidance (as reported) & 0.1986 \\
\emph{exact} base $+$ learned guidance & \textbf{0.0061} \\
learned base $+$ \emph{exact} guidance & 0.0517 \\
\multicolumn{2}{@{}l}{\emph{coarse}} \\
learned base $+$ learned guidance (as reported) & 0.1825 \\
\emph{exact} base $+$ learned guidance & \textbf{0.0017} \\
learned base $+$ \emph{exact} guidance & 0.0518 \\
\bottomrule
\end{tabular}
\caption{DGM-post error attribution, holding one factor exact. Lower is
better. The exact base dominates at soft and coarse; at clean the two
substitutions are comparable.}
\label{tab:oracle-ablation}
\end{table}

\section{MPRA library and HydraFlow details}
\label{sec:appendix-mpra}
This appendix describes the MPRA library, HydraFlow implementation, and
additional throughput and scaffold evaluations from Section~\ref{sec:fixed50}.
All experiments were run on a single NVIDIA A100 GPU with 40\,GB of memory.

\subsection{MPRA library}
\label{sec:appendix-data-fixed50}
We use a random synthetic library of 50\,nt sequences without padding.
The target combines measured mean ribosome load (MRL), predicted by a BiGRU
for generated sequences, and minimum free energy (MFE), computed by ViennaRNA
\citep{lorenz2011viennarna}, using the MPRA data of Sample et al.~\citep{sample2019human}:
$y=1\{\mathrm{MRL}\ge p_{80}^{\mathrm{MRL}}\wedge
\mathrm{MFE}\ge p_{80}^{\mathrm{MFE}}\}$.
Here $p_{80}^{m}$ denotes the empirical 80th percentile of metric $m$ in the
full library, so each marginal criterion selects its upper 20\%. Because MFE
values are negative, high MFE corresponds to a less-negative folding-energy
value. The joint target is their intersection and contains $6.4\%$ of the
$280{,}000$ library sequences.

\new{\paragraph{Target rationale and GC evaluation.}
RNA secondary structure is an important consideration in mRNA design; for
example, LinearDesign optimizes MFE as a measure of structural
stability~\citep{zhang2023lineardesign}. In 5\('\)UTRs, stable structures can
inhibit translation initiation, with effects depending on their stability and
position~\citep{babendure2006control,eisenhut2020synthetic}.
We therefore pair high MRL with less-negative 5\('\)UTR MFE as a proxy for
weaker predicted structure. Although GC content is not part of the target,
\citet{babendure2006control} showed that hairpin stem GC content can affect
translation in reporter assays. \citet{watt2025epigenetic} also reported that
higher 5\('\)UTR GC content was associated with reduced translation under
hypoxia. We use GC content to assess distributional fidelity to the target
subset, not biological improvement.}

\subsection{Evaluation predictor calibration}
\label{sec:appendix-predictor}
\begin{figure}[H]
\centering
\begin{minipage}[c]{0.52\linewidth}
  \centering
  \includegraphics[width=\linewidth]{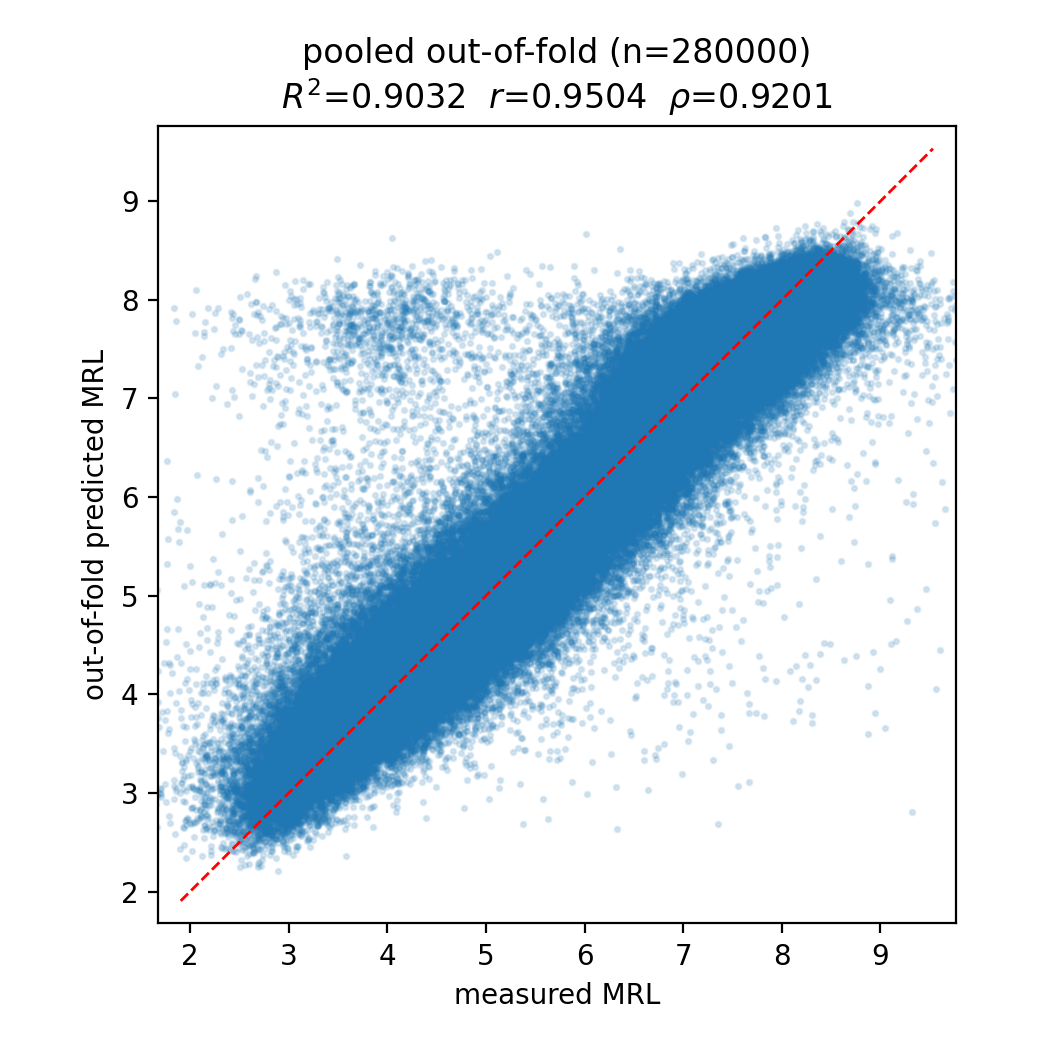}
  \caption{\new{Held-out predictions for all $280{,}000$ sequences. The
  dashed line is $y=x$.}}
  \label{fig:predictor-corr-fixed50}
\end{minipage}\hfill
\begin{minipage}[c]{0.44\linewidth}
  \centering
  \small
  \begin{tabular}{@{}lrrr@{}}
  \toprule
  Fold & $R^2$ & $r$ & $\rho$ \\
  \midrule
  1 & 0.9000 & 0.9488 & 0.9170 \\
  2 & 0.9084 & 0.9536 & 0.9245 \\
  3 & 0.8994 & 0.9488 & 0.9177 \\
  4 & 0.8976 & 0.9476 & 0.9165 \\
  5 & 0.9105 & 0.9543 & 0.9271 \\
  \midrule
  mean & 0.9032 & 0.9506 & 0.9206 \\
  s.d. & 0.0053 & 0.0028 & 0.0044 \\
  \bottomrule
  \end{tabular}
  \captionof{table}{\new{Metrics on each held-out fold with mean and standard deviation.}}
  \label{tab:predictor-calibration}
\end{minipage}
\end{figure}

The target-attainment analysis uses a BiGRU MRL
predictor~\citep{cho2014learning,karollus2021predicting} trained on the
measured labels. \new{Table~\ref{tab:fixed50-main} and the guidance-strength
sweep use five predictor fits (Section~\ref{sec:appendix-predictor-dep}).
Evaluating each of the $280{,}000$ library sequences with its held-out fold
gives pooled $R^2=0.9032$, Pearson $r=0.9504$, and Spearman $\rho=0.9201$
(Figure~\ref{fig:predictor-corr-fixed50}; fold metrics in
Table~\ref{tab:predictor-calibration}).} MFE is computed
directly with ViennaRNA, and uAUG is counted from the generated sequence text.

\subsection{HydraFlow architecture and training}
\label{sec:appendix-hydraflow}
The denoiser $f_\theta(x_t,t,y)$ augments the pretrained HydraRNA encoder
\citep{li2025hybrid}, a hybrid state-space/attention RNA language model based
on Hydra~\citep{hwang2024hydra}, with DiT-style adaptive layer normalization
\citep{peebles2022scalable}. We combine the time and target embeddings as
\begin{equation}\label{eq:cond-vector}
  c =
  \mathrm{TimeMLP}\!\left(\mathrm{sinusoidal}(t)\right)
  + \mathrm{CondMLP}(y),
\end{equation}
where, for the fixed-50nt models, the two MLPs have dimensions
$1024\!\to\!128\!\to\!1024$ and $1\!\to\!128\!\to\!1024$, respectively.
At each block, the condition provides scale and shift parameters:
\begin{equation}\label{eq:adaln-zero}
  h' = h+\mathrm{Block}\!\left(
  (1+\lambda(c))\odot\mathrm{LN}(h)+\mu(c)
  \right),
\end{equation}
where the final projections producing $\lambda$ and $\mu$ are
zero-initialized. This initialization recovers the pretrained encoder at the
start of training. For classifier-free training, the target condition is
replaced by a null condition with probability $0.1$. Variable-length batches
are right-aligned as \texttt{PAD...PAD BOS content EOS}; the fixed-length MPRA
library needs no padding.

\paragraph{Optimization.} All runs use Adam~\citep{kingma2015adam} with bf16 mixed precision, batch
size $128$, and sequences packed to $52$ tokens ($50$\,nt plus \texttt{BOS}
and \texttt{EOS}). The unconditional and CFG-conditional backbones train for
$50$ epochs at learning rate $10^{-4}$. \new{The guidance models train for
$30$ epochs from a copy of the unconditional backbone, which is frozen for
the first two epochs and then fine-tuned at a learning rate of $10^{-5}$.
The guidance heads use a learning rate of $10^{-4}$.}

\subsection{Throughput and scaffolded generation}
\label{sec:supp-throughput}
The following tables and figures provide the throughput, guidance-strength,
and scaffold analyses for Section~\ref{sec:fixed50}.

\paragraph{Common baselines and sample sizes.} Each comparison includes
unconditional generation, all real sequences, and the real target subset.
Guided methods are evaluated at $\gs=1$ unless a strength sweep is specified.
Each guided group contains $5000$ sequences before validity filtering, and the
unconditional baseline $20{,}000$.

\vspace*{\fill}

\begin{table}[H]
\centering
\small
\begin{tabular}{@{}lrrrrr@{}}
\toprule
& & \multicolumn{3}{c}{yield at} \\
\cmidrule(lr){3-5}
Method & forward/step & $\gs=1$ & $\gs=2$ & $\gs=3$ \\
\midrule
uncond & 1 & \new{5.28} & -- & -- \\
Logit-CFG & 2 & \new{12.76} & \new{27.39} & \new{37.43} \\
PFG & 2 & \new{12.62} & \new{27.37} & \new{37.65} \\
D-CFG & 2 & \new{12.62} & \new{27.31} & \new{37.93} \\
PG-rate / DGM-rate & 51 & \new{0.59} & 1.07 & 1.37 \\
DGM-post & 2 & \new{\textbf{13.87}} & \new{26.81} & \new{34.83} \\
\bottomrule
\end{tabular}
\caption{Cost-corrected yield across guidance strengths. Yield is joint hit
rate (\%) divided by forward evaluations per sampling step; the corresponding
hit rates are in Table~\ref{tab:supp-sweep}.}
\label{tab:supp-throughput}
\end{table}

\begin{table}[H]
\centering
\footnotesize
\setlength{\tabcolsep}{3pt}
\begin{tabular}{@{}ll rrr rrrr rr rr@{}}
\toprule
& & \multicolumn{3}{c}{Hit rate (\%) $\uparrow$}
& \multicolumn{4}{c}{Normalized $W_1$ (\%) $\downarrow$}
& uAUG & invalid & \multicolumn{2}{c}{Diversity (edit) $\uparrow$} \\
\cmidrule(lr){3-5}\cmidrule(lr){6-9}\cmidrule(lr){12-13}
Method & $\gs$ & joint & MRL & MFE & MRL & MFE & GC & mean & (\%) & (\%) & self & ref \\
\midrule
real (all) & -- & 6.4 & 20.0 & 20.3 & 100 & 100 & 100 & 100 & 1.55 & -- & 20.40 & 20.53 \\
real (target) & -- & 100.0 & 100.0 & 100.0 & 0 & 0 & 0 & 0 & 0.48 & -- & 19.97 & 19.95 \\
uncond & -- & \new{5.3} & \new{15.9} & 18.7 & \new{100} & 103 & 100 & 101 & 1.63 & 0.01 & 20.42 & 20.61 \\
\midrule
\multicolumn{13}{l}{\emph{classifier-free family}} \\
Logit-CFG & 1 & \new{25.5} & \new{40.2} & 53.9 & 69 & 37 & 24 & 43 & 1.12 & 0.00 & 19.89 & 19.94 \\
          & 2 & \new{54.8} & \new{64.0} & 82.5 & 44 & 29 & 128 & 67 & 0.70 & 0.02 & 18.65 & 19.58 \\
          & 3 & \new{74.9} & \new{78.0} & 95.3 & \new{27} & 48 & 219 & 98 & 0.43 & 10.34 & 16.95 & 19.37 \\
PFG & 1 & \new{25.2} & \new{39.6} & 53.8 & 69 & 37 & 23 & 43 & 1.09 & 0.00 & 19.85 & 19.97 \\
    & 2 & \new{54.7} & \new{63.7} & 83.0 & 43 & 29 & 126 & 66 & 0.68 & 0.00 & 18.64 & 19.58 \\
    & 3 & \new{75.3} & \new{78.6} & \new{95.2} & 25 & 48 & 220 & 98 & 0.40 & 10.78 & 16.93 & 19.38 \\
D-CFG & 1 & \new{25.2} & \new{39.6} & 53.8 & 69 & 37 & 23 & 43 & 1.09 & 0.00 & 19.86 & 19.97 \\
      & 2 & \new{54.6} & \new{63.6} & 83.0 & 43 & 29 & 126 & 66 & 0.68 & 0.00 & 18.58 & 19.58 \\
      & 3 & \new{\textbf{75.9}} & \new{79.0} & \textbf{95.4} & 25 & 48 & 220 & 98 & 0.40 & 11.12 & 16.92 & 19.38 \\
\midrule
\multicolumn{13}{l}{\emph{predictor-guided family}} \\
PG-rate & 1 & \new{30.2} & \new{54.7} & \new{49.5} & \new{37} & 42 & \textbf{4} & \textbf{27} & 0.68 & 0.02 & 20.11 & 20.08 \\
                   & 2 & \new{54.6} & \new{75.6} & 70.8 & 20 & \textbf{20} & 53 & 31 & 0.47 & 0.02 & 19.70 & 19.88 \\
                   & 3 & \new{70.0} & \new{84.9} & 81.7 & \new{12} & 22 & 92 & \new{42} & 0.38 & 0.00 & 19.34 & 19.77 \\
DGM-post & 1 & \new{27.7} & \new{55.0} & 45.3 & 36 & 47 & 6 & 30 & 0.63 & 0.04 & \textbf{20.18} & 20.14 \\
         & 2 & \new{53.6} & \new{79.6} & 65.9 & \new{14} & 22 & 51 & \textbf{29} & 0.34 & 0.14 & 19.80 & 19.96 \\
         & 3 & \new{69.7} & \new{\textbf{89.9}} & 77.3 & \textbf{7} & 21 & 88 & \textbf{39} & 0.24 & 0.44 & 19.46 & 19.89 \\
\bottomrule
\end{tabular}
\caption{Guidance-strength sweep with $n=5000$ draws per guided cell and
$20{,}000$ for uncond. The table
reports target hit rates, normalized $W_1$, uAUG frequency, invalidity, and
diversity. Invalid samples are sequences not decoded as 50 pure ATGC
nucleotides; other metrics use valid samples only. Diversity is the nearest
neighbour edit distance within the generated pool (self) or the real target
pool (ref), using a common pool size of $4000$.}
\label{tab:supp-sweep}
\end{table}

\vspace*{\fill}
\clearpage

\begin{figure}[H]
\centering
\includegraphics[width=\linewidth]{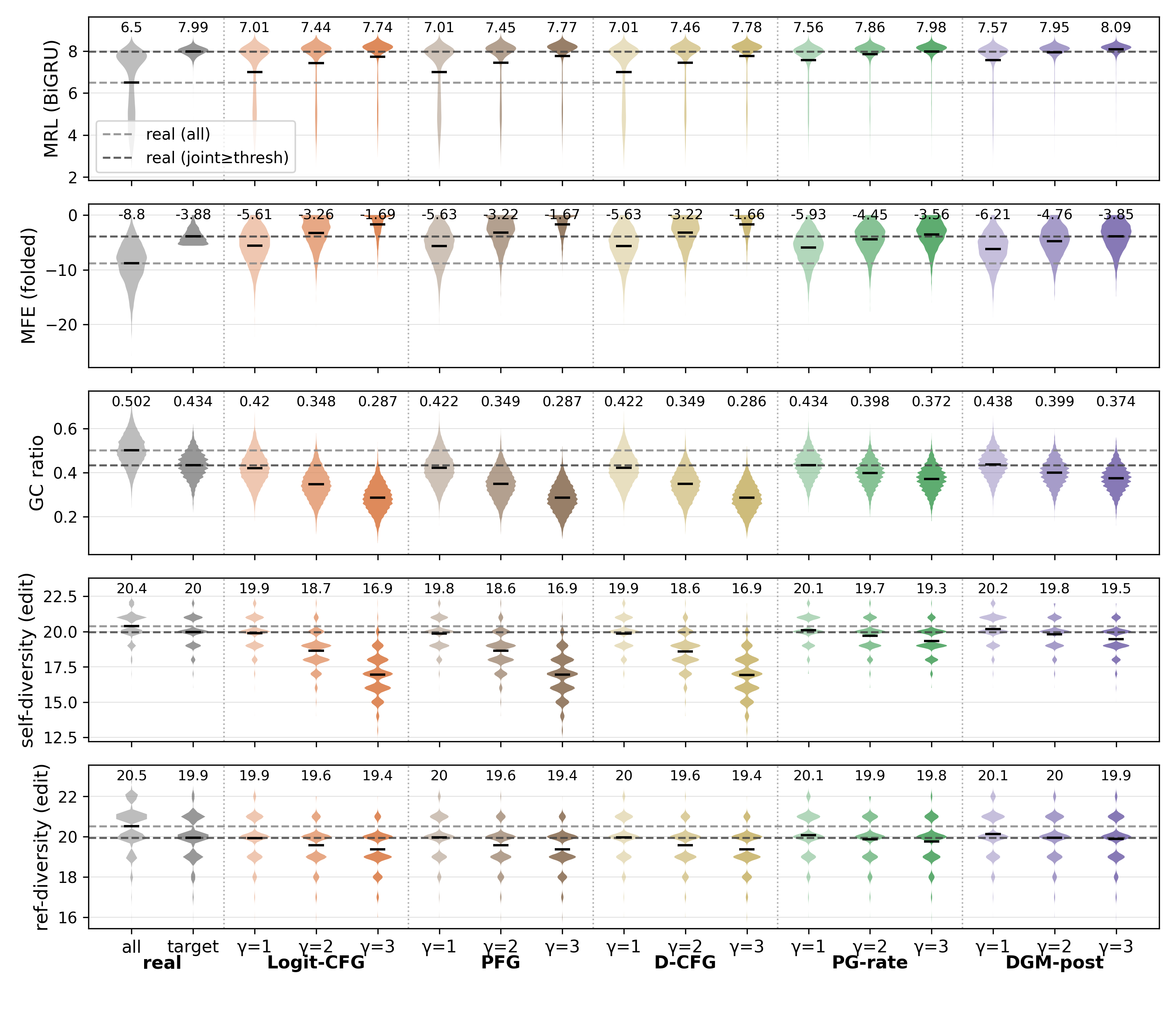}
\caption{Metric distributions for the guidance-strength sweep in
Table~\ref{tab:supp-sweep} on the fixed-50\,nt library. Violins show valid
samples, black bars and numbers show means, and dashed lines mark real-library
reference means. The bottom panels report minimum edit distances:
\texttt{self} measures each method's nearest-neighbour distance within its
generated pool and reflects internal diversity, whereas \texttt{ref} measures
the distance to the nearest sequence in the real target pool and reflects
proximity to the data distribution. The consistently nonzero \texttt{ref}
distances suggest that the model does not simply copy sequences from the real
target pool.}
\label{fig:fixed50-sweep}
\end{figure}

\begin{figure}[H]
\centering
\includegraphics[width=\linewidth]{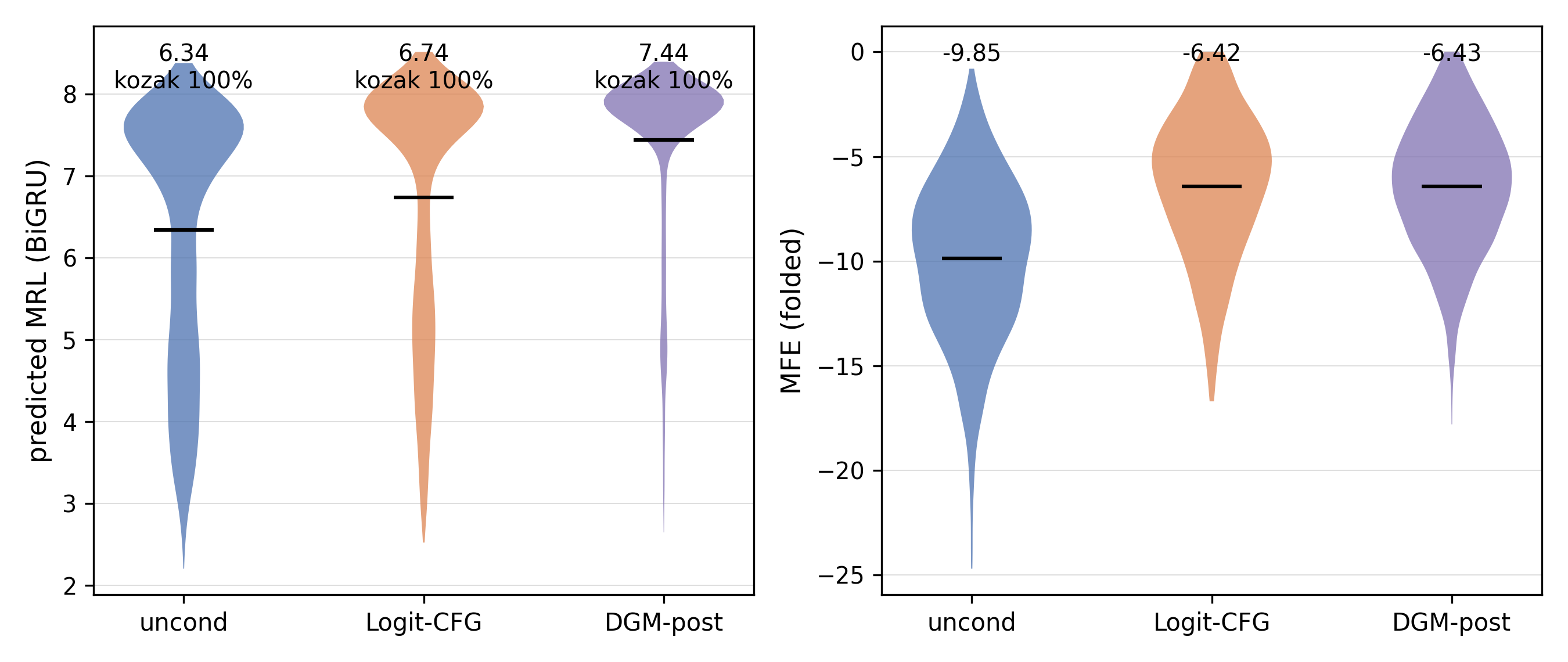}
\caption{Generation from a Kozak-like \texttt{GCCACC} scaffold
\citep{kozak1987analysis}. Both classifier-free and predictor-guided methods
increase MRL while retaining the scaffold.}
\label{fig:supp-kozak}
\end{figure}

\begingroup\revisioncolor
\section{Robustness of the evaluation}
\label{sec:appendix-robustness}

We examine sensitivity to the evaluation predictor
(Section~\ref{sec:appendix-predictor-dep}), and joint distributional agreement
(Section~\ref{sec:appendix-joint}).

\subsection{Dependence on the evaluation predictor}
\label{sec:appendix-predictor-dep}

The BiGRU in Section~\ref{sec:appendix-predictor} is used only for evaluation;
generators and guidance heads use labels derived from measured MRL and computed
MFE. Tables~\ref{tab:fixed50-main} and~\ref{tab:supp-sweep} average MRL-derived
metrics over five predictor fits. \new{Figures~\ref{fig:fixed50-sweep}
and~\ref{fig:supp-kozak} pool all five fits' predictions of every sequence
rather than averaging them per sequence, which would shrink the spread the
violins show; the pooled means equal the fold means the tables report.}

To assess sensitivity to the training library, we also trained five predictors
on a disjoint library of $106{,}530$ variable-length (25--100\,nt)
5\('\)UTRs~\citep{sample2019human}, reaching $R^2=0.7391 \pm 0.0213$ and
Spearman $\rho=0.8518 \pm 0.0097$ in cross-validation. That library is measured
on a different ribosome-load scale, so the external ensemble is normalised in
its own output space (Table~\ref{tab:predictor-robustness}). Across the $16$
generated pools the two ensembles rank the methods alike, with a Spearman
correlation of $0.988$ between the columns and $0.997$ once the internal
ensemble is referenced to its own output as well. Both predictors rely on
polysome-profiling data, so correlated prediction errors on generated sequences
remain possible.

\begin{table}[!htbp]
\centering
\footnotesize
\begin{tabular}{@{}ll rr@{}}
\toprule
          & & internal & external \\
Method & $\gs$ & (measured ref.) & (own output) \\
\midrule
uncond    & --  & $99.4 \pm 1.9$ & $99.0 \pm 0.5$ \\
\midrule
Logit-CFG & 1 & $69.2 \pm 1.4$ & $69.5 \pm 0.8$ \\
          & 2 & $44.2 \pm 0.9$ & $44.8 \pm 1.2$ \\
          & 3 & $26.8 \pm 0.7$ & $28.4 \pm 1.2$ \\
PFG       & 1 & $69.1 \pm 1.4$ & $69.1 \pm 0.8$ \\
          & 2 & $43.2 \pm 0.9$ & $43.4 \pm 1.1$ \\
          & 3 & $25.2 \pm 0.6$ & $26.6 \pm 1.3$ \\
D-CFG     & 1 & $69.1 \pm 1.4$ & $69.1 \pm 0.8$ \\
          & 2 & $42.9 \pm 0.9$ & $43.1 \pm 1.1$ \\
          & 3 & $24.8 \pm 0.5$ & $26.1 \pm 1.3$ \\
\midrule
PG-rate   & 1 & $36.7 \pm 1.1$ & $28.0 \pm 0.8$ \\
          & 2 & $19.8 \pm 0.9$ & $13.1 \pm 0.8$ \\
          & 3 & $12.5 \pm 0.7$ & $9.9 \pm 0.9$ \\
DGM-post  & 1 & $36.5 \pm 1.2$ & $27.3 \pm 0.8$ \\
          & 2 & $14.3 \pm 0.9$ & $8.8 \pm 0.7$ \\
          & 3 & $\mathbf{6.8} \pm 0.2$ & $\mathbf{6.6} \pm 1.0$ \\
\bottomrule
\end{tabular}
\caption{MRL normalised $W_1$ (\%, $\downarrow$; Eq.~\eqref{eq:nw1}),
$n=5000$ per pool, as means and standard deviations over five fits. The
internal ensemble uses the measured reference of
Tables~\ref{tab:fixed50-main} and~\ref{tab:supp-sweep}; the external one
predicts a differently scaled target, so it scores its own reference clouds.}
\label{tab:predictor-robustness}
\end{table}

\subsection{Multivariate distributional agreement}
\label{sec:appendix-joint}

Marginal $W_1$ does not capture dependence between properties. We therefore
measure joint distributional agreement using sliced Wasserstein distance
(SWD), which averages projected $W_1$ over random unit directions:
\begin{equation}\label{eq:swd}
\mathrm{SWD}(P,Q) = \E_{\theta \sim \mathcal{U}(\mathbb{S}^{d-1})}
    \big[\, W_1(\theta_\sharp P,\ \theta_\sharp Q) \,\big],
\end{equation}
We standardise each property against the real library and use the same $500$
directions for all pools. SWD is normalised by the full-library-to-target
distance, with $100$ as the baseline and $0$ indicating no discrepancy in the
sampled projections.

Predictor-guided methods have lower three-property SWD than classifier-free
methods at every guidance strength (Table~\ref{tab:swd}); at $\gs=3$,
DGM-post scores $45$ versus $112$ for classifier-free methods. For DGM-post
at $\gs=3$, MRL--MFE SWD is $16$, whereas both GC-containing pairs exceed
$50$. MFE--GC correlation follows a different trend: classifier-free methods
approach the target correlation ($-0.273$) as $\gs$ increases, while
predictor-guided methods are closest at $\gs=2$.

\begin{table}[htbp]
\centering
\footnotesize
\begin{tabular}{@{}ll r rrrr r@{}}
\toprule
& & marginal & \multicolumn{4}{c}{normalised SWD $\downarrow$}
& $\rho$(MFE,GC) \\
\cmidrule(lr){4-7}
Method & $\gs$ & mean $W_1$ & MRL-GC & MFE-GC & MRL-MFE & all three & (target $-0.273$) \\
\midrule
uncond    & -- & -- & 99 & 102 & 101 & 101 & $-0.609$ \\
\midrule
Logit-CFG & 1 & 43 & 54 & 38 & 55 & 50 & $-0.521$ \\
          & 2 & 67 & 89 & 76 & 38 & 71 & $-0.431$ \\
          & 3 & 98 & 139 & 129 & 43 & 112 & $-0.347$ \\
PFG       & 1 & 43 & 54 & 37 & 56 & 50 & $-0.544$ \\
          & 2 & 66 & 88 & 75 & 38 & 70 & $-0.464$ \\
          & 3 & 98 & 139 & 129 & 43 & 112 & $-0.377$ \\
D-CFG     & 1 & 43 & 54 & 37 & 56 & 50 & $-0.544$ \\
          & 2 & 66 & 88 & 75 & 38 & 70 & $-0.464$ \\
          & 3 & 98 & 139 & 129 & 43 & 112 & $-0.377$ \\
\midrule
PG-rate   & 1 & 27 & \textbf{27} & 34 & 41 & 36 & $-0.371$ \\
          & 2 & 31 & 37 & 35 & 22 & 33 & $-0.240$ \\
          & 3 & 42 & 59 & 55 & \textbf{19} & 48 & $-0.196$ \\
DGM-post  & 1 & 30 & \textbf{27} & 39 & 44 & 39 & $-0.382$ \\
          & 2 & 29 & 34 & 35 & 20 & \textbf{31} & $-0.225$ \\
          & 3 & 39 & 55 & 53 & \textbf{16} & 45 & $-0.160$ \\
\bottomrule
\end{tabular}
\caption{Joint distributional agreement, $n=5000$ per pool. SWD compares the
indicated property pairs or all three properties, with $100$ the full-library
baseline and $0$ no discrepancy. The last column is each pool's MFE--GC
correlation; the target value is $-0.273$.}
\label{tab:swd}
\end{table}

\endgroup

\end{document}